\documentclass[11pt]{article}
\usepackage[utf8]{inputenc}
\usepackage{latexsym}
\usepackage{amsmath}
\usepackage{amssymb}
\usepackage{amsthm}
\usepackage{bbm}
\usepackage{graphicx}
\usepackage{pictexwd,dcpic}
\usepackage{subfigure}
\usepackage{dcolumn} 
\usepackage{braket}
\usepackage{bm}
\usepackage{cite}
\usepackage{yhmath}
\usepackage{import}
\usepackage{xifthen}
\usepackage{transparent}
\usepackage{geometry}
\usepackage{authblk} 
\usepackage{mathtools}

\usepackage[usenames,dvipsnames]{color}
\usepackage[]{hyperref}

\usepackage{cleveref}
\usepackage{youngtab}
\usepackage{tikz}
\usepackage{tikz-cd}
\usetikzlibrary{ decorations.markings}

\usepackage{geometry}

\usetikzlibrary{arrows}
\usepackage{fancyhdr}
\usepackage{xcolor}
\newsavebox\MBox

\usepackage{setspace}
\usepackage{a4wide}
\usepackage{amsthm,array,booktabs}
\usepackage{cancel}
\usepackage{tikz}
\usepackage{amscd}
\usepackage{latexsym,cite}
\usepackage{ytableau}
\usepackage{scalerel}
\usepackage{calc}

\numberwithin{equation}{section}

\newcommand{\Gr}{\mathrm{Gr}}

\newcommand{\sx}{\{x\}}
\newcommand{\sy}{\{y\}}
\newcommand{\bK}{\overline{K}}

\newcommand{\Xp}{X_{\Pi}}
\newcommand{\Yp}{Y_{\Pi}}
\newcommand{\bk}[2]{\langle#1|#2\rangle}
\newcommand{\bx}{\bm{x}}

\newcommand{\Fl}{\mathrm{Fl}}

\newcommand{\ZZ}{\mathbb{Z}}
\newcommand{\CC}{\mathbb{C}}
\newcommand{\cO}{\mathcal{O}}
\newcommand{\vir}{\mathrm{vir}}
\newcommand{\Mbar}{\overline{M}}
\newcommand{\ev}{\mathrm{ev}}

\newcommand{\QK}{\mathrm{QK}}

\newcommand{\vac}{|\Omega\rangle}
\newcommand{\Psia}{|\Psi_{a}(u)\rangle}
\newcommand{\trmat}{\mathsf{t}}

\theoremstyle{plain}
\newtheorem{theorem}{Theorem}

\theoremstyle{remark}
\newtheorem{remark}{Remark}

\title{Quantum Integrable Model for the Quantum K-theory of Grassmannians with Level Structure}
\author{Jirui Guo}
\affil[]{School of Mathematical Sciences,
Institute for Advanced Study,\protect\\ 
and Key Laboratory of Intelligent Computing and Applications,\protect\\
Tongji University, Shanghai 200092, China} 
\date{jrkwok@tongji.edu.cn}

\begin{document}
\maketitle
\begin{abstract}

In this paper, we construct an integrable system whose underlying Frobenius algebra gives rise to the equivariant quantum K-theory of Grassmannians with level structure. This construction involves coupling a spin chain to a bosonic chain or a different type of spin chain, depending on whether the level is positive or negative. We show that the Bethe ansatz equations match the relations of the quantum K-ring and define the Frobenius structure on a subsector of the Hilbert space, from which a TQFT structure emerges. By an explicit computation of the correlation functions, we show that this TQFT structure is equivalent to that of the 3d $\mathcal N=2$ Chern--Simons-matter theory for the quantum K-theory of Grassmannians with an appropriate choice of the Chern--Simons levels corresponding to the level structure. In particular, the Frobenius algebra is isomorphic to the algebra of BPS Wilson loops.

\end{abstract}
\newpage

\setcounter{tocdepth}{2}
\tableofcontents

\section{Introduction}\label{intro}

Quantum integrable systems have been shown to encode many important algebraic structures such as quantum cohomology and Verlinde algebra. In \cite{Gorbounov:2014bra}, it was shown that the underlying Frobenius algebra of the asymmetric five vertex spin chain, which depends on a parameter $\beta$, is isomorphic to the equivariant quantum cohomology of the Grassmannian when $\beta = 0$, and to the equivariant quantum K-theory ring of the Grassmannian when $\beta = -1$. The TQFT structure of this model was later studied in \cite{Ueda:2019qhg} to show that it reproduces the TQFT structure of the three-dimensional $\mathcal{N}=2$ $U(k)$ Chern--Simons-matter theory with $N$ fundamental chiral fields, whose algebra of BPS Wilson loops is identified with the quantum K-ring of Grassmannians \cite{Jockers2018, Jockers:2019lwe}. 

In the present work, we construct an integrable model for the quantum K-theory of Grassmannians with level structure. 

Quantum cohomology deforms the cup product of a smooth projective variety
$X$ by genus-zero Gromov--Witten invariants, which are intersection
numbers on moduli spaces of stable maps.  Quantum K-theory, introduced by
Givental and Lee \cite{givental-wdvv,lee-foundations,givental-lee},
replaces intersection numbers by holomorphic Euler characteristics: the
virtual fundamental class is replaced by the \emph{virtual structure
sheaf} $\cO^{\vir}$, and integration by the pushforward in K-theory.

The quantum K-theory of Grassmannians $X=\Gr(k,N)$ has been studied extensively and enjoys three special features. The structure constants of the quantum
K-ring are \emph{polynomial} in the Novikov variable $Q$
\cite{buch-mihalcea,bcmp-cominuscule}; the invariants can be computed by
\emph{classical} K-theoretic intersection theory on two-step flag
varieties (``quantum equals classical'') \cite{buch-mihalcea}; and the
ring admits an explicit Whitney-type presentation, conjectured by
Givental--Lee and proved by Gu--Mihalcea--Sharpe--Zou
\cite{gmsz-wilson,gmsz-symplectic}.  The $J$-function, a $q$-hypergeometric
generating series for one-pointed descendant invariants, is known
explicitly through K-theoretic abelianization
\cite{givental-tonita,wen,givental-yan}.

The theory of \emph{level
structures} introduced by Ruan--Zhang \cite{ruan-zhang-level} twists the virtual structure sheaf by a power of a determinant line bundle.
This modification is the mathematical counterpart of a Chern--Simons
level \cite{Huq-Kuruvilla:2025nlf} and leads
to the Verlinde/Grassmannian correspondence identifying level-$\ell$
quantum K-invariants of $\Gr(n,n+\ell)$ with GL$(n)$ Verlinde numbers
\cite{ruan-zhang-vg}.

In our construction of the integrable system for the quantum K-theory of Grassmannians with twisting given by $\det^{-\ell}\mathcal S$, where $\mathcal S$ is the tautological bundle, we need to distinguish the $\ell > 0$ and the $\ell < 0$ cases. We start with an $R$-matrix arising from a Drinfeld twist of the universal $R$-matrix of $U_q(\mathfrak sl_2)$ in the fundamental representation. In both cases, two types of Lax operators are required. In the case of positive level, the system is a coupled spin-boson system, one of the Lax operators generate a spin chain while the other generates a $q$-boson chain. In the case of negative level, each of the Lax operators generates a spin chain though their vertex weights are different. In either case, the Bethe ansatz equations reproduce the ring relations of quantum K-theory of Grassmannians with level structure when $q \rightarrow 0$. For the Grassmannian $\Gr(k,N)$, the number of sites in the first chain is equal to $N$ and the number of sites of the second chain is equal to $|\ell|$, while $k$ is the number of excitations. The duality between $\Gr(k,N)$ and $\Gr(N-k,N)$ corresponds to an isomorphism between two sectors of the integrable system, one from the spin-boson chain, one from the spin-spin chain.

The integrable system constructed in this paper incorporates the models studied in \cite{Gorbounov:2014bra, Ueda:2019qhg, Korff:2013rsa, KORFF2010200} as special cases. Therefore, in these special cases, the algebraic structure recovers the quantum cohomology and the quantum K-ring of $\Gr(k,N)$ without level structure, and also the Verlinde algebra of $\widehat{\mathfrak{sl}}(\ell)_k$ and its quantum deformation respectively. See Remarks \ref{remarkVerlinde} and \ref{remarkCoho} in Sec. \ref{sec:ABA}.

As in \cite{Ueda:2019qhg}, this correspondence can be further tested by examining the Bethe/gauge correspondence between the integrable model and the three-dimensional $\mathcal N = 2$ Chern--Simons-matter (CS-matter) theory for Grassmannians, which has gauge group $U(k)$ and $N$ chiral fields in the fundamental representation. When the CS-matter theory is compactified on $\Sigma_g \times S^1$, where $\Sigma_g$ is a genus-$g$ Riemann surface, the OPE of the BPS Wilson loops defines an algebra, which is isomorphic to the equivariant quantum K-theory of the target K\"ahler manifold of the Higgs branch \cite{Kapustin2013, Jockers2018, Jockers:2019lwe}. In this context, there is an explicit dictionary between the Chern--Simons levels and the level structure of the quantum K-theory for flag manifolds \cite{Huq-Kuruvilla:2025nlf}. We will see that the Frobenius algebra (also known as Bethe algebra) and the TQFT structure defined by the integrable system match those given by the CS-matter theory.

The organization of this paper is as follows. We review the basic ingredients of quantum K-theory and the level structure of Grassmannians in Sec. \ref{sec:general}. In Sec. \ref{sec:main}, we explicitly construct the integrable system, derive the Bethe ansatz equations, define the Frobenius algebra and TQFT structure and compute the norm of the Bethe states. Sec. \ref{sec:CSM} is devoted to the Bethe/gauge correspondence between the integrable system and the CS-matter theory. We end with conclusions and outlook in Sec. \ref{sec:conclusion}.

\section{Quantum K-theory of Grassmannians with level structure}\label{sec:general}

In this section, we review the basic notions related to quantum K-theory of Grassmannians with level structure. 



Let $X$ be a smooth projective variety, $K(X)$ be the Grothendieck ring of vector bundles on $X$ and $\Mbar_{g,n}(X,\beta)$ be the Kontsevich moduli space of $n$-pointed,
genus-$g$, degree-$\beta$ stable maps to $X$. $\Mbar_{g,n}(X,\beta)$ carries evaluation maps
$\ev_i$ to $X$ and the universal cotangent line bundles $L_i$ at the marked
points. Lee \cite{lee-foundations} constructed the virtual structure
sheaf $\cO^{\vir}$, a class in the Grothendieck group
$K_0\bigl(\Mbar_{g,n}(X,\beta)\bigr)$.
The (permutation-equivariant) \emph{K-theoretic Gromov--Witten
invariants} are the Euler characteristics
\[
\big\langle E_1 L_1^{a_1},\dots,E_n L_n^{a_n}\big\rangle_{g,n,\beta}
=\chi\Big(\Mbar_{g,n}(X,\beta),\;
\cO^{\vir}\otimes{\textstyle\bigotimes_i}\,
\ev_i^*(E_i)\,L_i^{a_i}\Big)\in\ZZ,
\]
where $E_i\in K(X),\ a_i\in\ZZ_{\geq 0}$.


Let $\{\Phi_a\}$ and $\{\Phi^a\}$ be bases of $K(X)$ dual for the Mukai
pairing $(u,v)=\chi(u\otimes v)$, where $\chi(\cdot)$ is the Euler characteristic. The \emph{small quantum
K-ring} $\QK(X)$ is a deformation of the Grothendieck group $K(X)$ over a Novikov ring
\cite{givental-wdvv,lee-foundations}. Let $Q$ be the Novikov variable. The small quantum K-product is the Novikov-linear product characterized by the Frobenius condition
\[
(a \star b,c) = \sum_{\beta \in H_2(X,\ZZ)} Q^{\beta} \big\langle a,b,c \big\rangle_{0,3,\beta},
\]
or equivalently
\[
a \star b = \sum_{\beta \in H_2(X,\ZZ)} \sum_c \big\langle a,b,\Phi_c \big\rangle_{0,3,\beta} \Phi^c.
\]
Unlike in quantum cohomology, the
structure constants are a priori power series in $Q$, finiteness
(polynomiality in $Q$) is a theorem for Grassmannians
\cite{buch-mihalcea} and cominuscule varieties \cite{bcmp-cominuscule}.



For the Grassmannian $X=\Gr(k,N)$ with tautological subbundle $\mathcal S$ of rank $k$ and the universal
quotient bundle $\mathcal Q$ of rank $N-k$, the Grothendieck ring $K(X)$ has a
$\ZZ$-basis of \emph{Schubert structure sheaves}
$\cO_\lambda=[\cO_{X_\lambda}]$ indexed by partitions $\lambda$ in the
$k\times(N-k)$ rectangle; multiplication is governed by Buch's
K-theoretic Littlewood--Richardson rule \cite{buch-lr}.  Since
$H_2(X,\ZZ)=\ZZ$, the Novikov ring is $\ZZ[\![Q]\!]$. In the Schubert class basis
\[
\cO_\lambda \star \cO_\mu = \sum_{d\geq 0}Q^d\sum_{\sigma} N_{\,\,\,\lambda\mu}^{(d)\sigma} \cO_\sigma,
\]
where $N_{\,\,\,\lambda\mu}^{(d)\sigma} = \chi\Big(\Mbar_{0,3}(\mathrm{Gr}(k,N),d),\;
\cO^{\vir}\otimes \ev^*_1 \cO_\lambda \otimes \ev^*_2 \cO_\mu \otimes \ev^*_3 \cO^\sigma \Big)$.

Classically, $K(\Gr(k,N))$ is generated by the exterior powers
$\Lambda^i \mathcal S$, $\Lambda^j \mathcal Q$ subject to the Whitney relation
$\lambda_y(\mathcal S)\lambda_y(\mathcal Q)=(1+y)^N$, which is a consequence of the short exact sequence
$0\to \mathcal S\to\cO^N\to \mathcal Q\to 0$, where $\lambda_y(V)=\sum_i y^i\Lambda^iV$.
It was shown in
\cite{gmsz-symplectic,gmsz-wilson} that
the small quantum K-ring of $\Gr(k,N)$ is the algebra over
$\ZZ[[Q]]$ generated by $\Lambda^i \mathcal S$, $\Lambda^j \mathcal Q$ with the
deformed Whitney relation
\begin{equation}\label{eq:whitney}
\lambda_y(\mathcal S)\star\lambda_y(\mathcal Q)
=(1+y)^N-\frac{Q}{1-Q}\,y^{\,N-k}\det(\mathcal Q)\star\bigl(\lambda_y(\mathcal S)-1\bigr).
\end{equation}

Whitney-type presentations are now available
for partial flag varieties in general \cite{gmsxz-flags, HuqKuruvilla2409}.
After localization, the ring relations can be rewritten in terms of the Chern
roots $x_1,\dots,x_k$ of $\mathcal S$ and the relations become Bethe-ansatz-type
equations corresponding to certain integrable systems. For the full flag variety the corresponding integrable system
is the \emph{relativistic} (finite-difference) Toda lattice
\cite{givental-lee}. For general flag varieties, the GL$(n)$ asymmetric five-vertex integrable model encodes the relations of the quantum K-ring \cite{Guo:2025cfh}. 



Level structures were introduced by Ruan--Zhang \cite{ruan-zhang-level}.
Let $R$ be a vector bundle on $X$.  On the moduli space of stable maps with universal curve
$\pi\colon\mathcal{C}\to\Mbar$ and universal evaluation map $\ev$,
define the \emph{level-$\ell$ determinant line bundle}
\[
D^{R,\ell}:=\bigl(\det R\pi_*\,\ev^*R\bigr)^{-\ell},
\]
and the \emph{level-$\ell$ quantum K-invariants}
\[
\big\langle E_1L_1^{a_1},\dots,E_nL_n^{a_n}\big\rangle^{R,\ell}_{g,n,d}
=\chi\Bigl(\Mbar_{g,n}(X,d),\;
\cO^{\vir}\otimes{\textstyle\bigotimes_i}\ev_i^*E_iL_i^{a_i}
\otimes D^{R,\ell}\Bigr).
\]
The pairing is twisted as well:
$(u,v)_{R,\ell}:=\chi\bigl(u\otimes v\otimes(\det R)^{-\ell}\bigr)$.
The case $\ell=0$ is ordinary quantum K-theory. The level-$\ell$ theory satisfies all
the axioms of ordinary quantum K-theory \cite{ruan-zhang-level}.
For $X=\Gr(k,N)$, one takes $R=\mathcal S$. We denote the equivariant quantum K-theory of $X$ with level $\ell$ by $QK^{\ell}_T(\Gr(k,N))$.

One can define the $I$- and $J$-functions, which are generating functions of the K-theoretic Gromov-Witten invariants. The ring relations of the quantum K-theory with level structure can be read off from the difference operators annihilating the $J$-function \cite{imt, huq-kuruvilla}. In the geometric window (a constraint on the level), $I$ and $J$-functions are identical \cite{givental-yan}.

The quantum K-theory of $\mathrm{Gr}(k,N)$ can be described by the ring of Wilson loops of the 3d $\mathcal{N}=2$ $U(k)$ Chern--Simons-matter theory with $N$ fundamental chiral multiplets. The Chern--Simons level of the gauge group splits into the $U(1)$ part $\kappa_{U(1)}$ and $SU(k)$ part $\kappa_{SU(k)}$. The Ruan--Zhang level equals the
$U(1)$ Chern--Simons level shifted by half the number of matter fields:
$\ell=\kappa_{U(1)}+\tfrac{N}{2}$
\cite{Huq-Kuruvilla:2025nlf,Ueda:2019qhg}. 
By a theorem of Yan \cite[Theorem 8]{Yan21}, the quantum K-theory of a Grassmannian twisted by $\det^{-\ell}\mathcal S$ coincides with the quantum K-theory of the dual Grassmannian twisted by $\det^{\ell}\mathcal S^\vee$, where $\mathcal S^\vee$ is the dual of $\mathcal S$. Dong--Wen proved the corresponding level correspondence
for K-theoretic $I$-functions under Grassmann duality \cite{dong-wen}.  Physically this is the IR duality of the $U(k)$ CS-matter theory with $N$ matter fields in the fundamental and the $U(N-k)$  theory with $N$ matter fields in the antifundamental \cite{Closset:2023vos}.

\section{The construction and algebraic structure of the integrable system}\label{sec:main}

In this section, we construct the integrable system whose Bethe algebra describes the quantum K-theory of Grassmannians with level structure. We write $Q$ for the Novikov variable and reserve $q$ for the integrable-system deformation parameter, with
\[
t=q^{2}.
\]
The equivariant $T=(\mathbb C^\times)^N$ weights are denoted by $\mu_1,\ldots,\mu_N$ when the target is $\operatorname{Gr}(k,N)$. Throughout, $\ell$ is an integer; the positive- and negative-level models will be constructed from $q$-boson and spin-chain factors, respectively.

\subsection{The algebraic Bethe ansatz}\label{sec:ABA}

The starting point of the integrable system is the R-matrix.
Let $V=\mathbb C^{2}=\operatorname{Span}_{\mathbb C}\{|\uparrow\rangle,|\downarrow\rangle\}$. In the ordered basis
\[
|\uparrow\uparrow\rangle,\qquad |\uparrow\downarrow\rangle,\qquad
|\downarrow\uparrow\rangle,\qquad |\downarrow\downarrow\rangle,
\]
the $R$-matrix is
\begin{equation}\label{R}
R(x)=
\begin{pmatrix}
x-t&0&0&0\\
0&t(x-1)&(1-t)x&0\\
0&1-t&x-1&0\\
0&0&0&x-t
\end{pmatrix}
\in\operatorname{End}(V\otimes V).
\end{equation}
It satisfies the Yang--Baxter equation with multiplicative spectral parameters,
\begin{equation}\label{YBE}
R_{12}(x)R_{13}(xy)R_{23}(y)
=
R_{23}(y)R_{13}(xy)R_{12}(x),
\end{equation}
where $R_{ab}(x)$ denotes the action of $R(x)$ on the tensor product of the $a$-th and $b$-th factors of $V \otimes V \otimes V$.
$R(x)$ can be obtained from the universal R-matrix of the quantum group $U_q(\mathfrak sl_2)$ through Baxterization and a Drinfeld twist. The universal R-matrix of $U_q(\mathfrak sl_2)$ in the fundamental representation reads
\[
r=
\begin{pmatrix}
q&0&0&0\\
0&1&0&0\\
0&q-q^{-1}&1&0\\
0&0&0&q
\end{pmatrix}.
\]
If we take $F=\operatorname{diag}(1,q^{-1/2},q^{1/2},1)$ and $F_{21}=PF_{12}P$, where $P$ is the flip operator, then
\[
R_{12}(x)=qF_{21}\bigl(xr_{21}^{-1}-r_{12}\bigr)F_{12}^{-1}.
\]

A Lax operator $L(x)\in\operatorname{End}(V\otimes W)$ is required to satisfy the RLL relation
\begin{equation}\label{RLL}
R_{12}(x/y)L_{1}(x)L_{2}(y)
=
L_{2}(y)L_{1}(x)R_{12}(x/y).
\end{equation}
The monodromy matrix is defined to be the product of a series of Lax operators $L^{(1)}(x), \cdots, L^{(N)}(x)$ with $L^{(i)}(x) \in \mathrm{End}(V \otimes W^{(i)})$:
\begin{equation}\label{monodromy}
T_0(x) = \prod_{i=1}^M L^{(i)}_{0i}(x),
\end{equation}
where the subscript $0$ refers to the common auxiliary space $V$ and the product is understood as composition of linear maps in $\mathrm{End}(V)$.
As a consequence of \eqref{RLL}, any monodromy matrix built from such Lax operators obeys the RTT relation
\begin{equation}\label{RTT}
R_{12}(u/v)T_{1}(u)T_{2}(v)
=
T_{2}(v)T_{1}(u)R_{12}(u/v).
\end{equation}
Writing
\[
T(x)=
\begin{pmatrix}
A(x)&B(x)\\
C(x)&D(x)
\end{pmatrix},
\]
where $A(x), B(x),C(x), D(x) \in \mathrm{End}(W^{(1)} \otimes \cdots \otimes W^{(N)})$,
we shall use the twisted transfer matrix
\begin{equation}\label{transfer}
\mathsf t(x)=A(x)+QD(x)
\end{equation}
with $Q$ being the Novikov variable.
The RTT relation \eqref{RTT} gives, in particular,
\begin{equation}\label{comAD}
\begin{aligned}
A(x)B(y)
&=\frac{tx-y}{x-y}B(y)A(x)
  +\frac{(1-t)y}{x-y}B(x)A(y),\\
D(x)B(y)
&=\frac{x-ty}{x-y}B(y)D(x)
  +\frac{t-1}{x-y}\,yB(x)D(y).
\end{aligned}
\end{equation}
Equivalently, defining
\begin{equation}\label{f&g}
f_t(x,y)=\frac{tx-y}{x-y},
\qquad
g_t(x,y)=\frac{(t-1)y}{x-y},
\end{equation}
these relations read
\begin{equation}\label{comADfg}
\begin{aligned}
A(x)B(y)&=f_t(x,y)B(y)A(x)-g_t(x,y)B(x)A(y),\\
D(x)B(y)&=f_t(y,x)B(y)D(x)+g_t(x,y)B(x)D(y).
\end{aligned}
\end{equation}
The RTT relation also implies
\begin{equation}\label{comBC}
[B(x),B(y)]=[C(x),C(y)]=0.
\end{equation}

In the following, we take two types of Lax operators in Eq. \eqref{monodromy} to build the monodromy matrix. Specifically, there are $N+|\ell|$ Lax operators in total, where $N \in \ZZ_{>0}, \ell \in \ZZ.$ The first $N$ Lax operators take the same form and generate a spin chain, we will call this chain the primary chain. The remaining $|\ell|$ Lax operators take another form and generate either a bosonic chain or a different spin chain depending on whether the level $\ell$ is positive or negative, we will call this chain the secondary chain. 

The Lax operator used on each of the $N$ spin sites of the primary chain is
\begin{equation}\label{Laxs}
L^{(s)}(x)=
\begin{pmatrix}
1-x&0&0&0\\
0&1-tx&(1-t)x&0\\
0&1-t&1-tx&0\\
0&0&0&t(1-x)
\end{pmatrix}.
\end{equation}
Equivalently, its operator-valued $2\times2$ form is
\[
L^{(s)}(x)=
\begin{pmatrix}
1-x+(1-t)x\,n&(1-t)x\,\sigma^-\\
(1-t)\sigma^+&1-tx-(1-t)n
\end{pmatrix},
\]
where $\sigma^+=|\uparrow\rangle\langle\downarrow|$,
$\sigma^-=|\downarrow\rangle\langle\uparrow|$, and
$n=|\downarrow\rangle\langle\downarrow|$. 

For $\ell = 0$, the monodromy matrix is
\begin{equation}\label{monodromy0}
T_0(x) = L^{(s)}_{0N}(x/\mu_N) \cdots L^{(s)}_{02}(x/\mu_2) L^{(s)}_{01}(x/\mu_1),
\end{equation}
where $\mu_1,\cdots,\mu_N$ are inhomogeneous parameters. The $k$-excitation sector of the integrable system defined by the monodromy matrix \eqref{monodromy0} recovers the equivariant quantum K-theory of the Grassmannian $\Gr(k,N)$. The BAE in the $t \rightarrow 0$ limit are exactly the relations of the quantum K-ring. Actually, this system is just the $\beta = -1$ limit of the model studied in \cite{Gorbounov:2014bra}, where it was shown that the Bethe algebra is isomorphic to $QK_T(\Gr(k,N))$.

For $\ell \neq 0$, we define two Lax operators $L^{(b)}(x)$ and $L^{(f)}(x)$ for $\ell > 0$ and $\ell < 0$ respectively to construct the secondary chain. The expressions of these Lax operators will be given below in Sec. \ref{sec:positive} and Sec. \ref{sec:negative} respectively.
The monodromy matrices in the positive- and negative-level cases are, respectively,
\begin{equation}\label{monodromy+}
T^{(+)}_{0}(x)=
T_0(x)
\prod_{j=1}^{|\ell|}L^{(b)}_{0j}(x)
=
\begin{pmatrix}
A_+(x)&B_+(x)\\
C_+(x)&D_+(x)
\end{pmatrix},
\end{equation}
and
\begin{equation}\label{monodromy-}
T^{(-)}_{0}(x)=
T_0(x)
\prod_{j=1}^{|\ell|}L^{(f)}_{0j}(x)
=
\begin{pmatrix}
A_-(x)&B_-(x)\\
C_-(x)&D_-(x)
\end{pmatrix},
\end{equation}
where $T_0(x)$ is defined in Eq. \eqref{monodromy0}, and all factors carry the same auxiliary space corresponding to the subscript $0$. Both monodromy matrices \eqref{monodromy+} and \eqref{monodromy-} satisfy the RTT relation \eqref{RTT}. Consequently, the corresponding twisted transfer matrices $\mathfrak{t}_\pm(x) = A_{\pm}(x) + Q D_{\pm}(x)$ satisfy $[\mathfrak t_\pm(u),\mathfrak t_\pm(v)]=0$. 
Let \[L^{(s)}_{0N}(x/\mu_N) \cdots L^{(s)}_{02}(x/\mu_2)L^{(s)}_{01}(x/\mu_1) = 
\begin{pmatrix}
A^{(s)}(x) & B^{(s)}(x) \\
C^{(s)}(x) & D^{(s)}(x).
\end{pmatrix}
\]
Similarly,
\[\prod_{j=1}^{|\ell|} L_{0j}^{(b)}(x) = 
\begin{pmatrix}
A^{(b)}(x) & B^{(b)}(x) \\
C^{(b)}(x) & D^{(b)}(x)
\end{pmatrix}, \qquad
\prod_{j=1}^{|\ell|} L_{0j}^{(f)}(x) = 
\begin{pmatrix}
A^{(f)}(x) & B^{(f)}(x) \\
C^{(f)}(x) & D^{(f)}(x)
\end{pmatrix}.
\]
Then 
\begin{equation}\label{decomABCD}
\begin{aligned}
A_{\pm}(x) = A^{(s)}(x) A^{(b/f)}(x)+B^{(s)}(x)C^{(b/f)}(x), \quad
&B_{\pm}(x) = A^{(s)}(x)B^{(b/f)}(x)+B^{(s)}(x)D^{(b/f)}(x),\\
C_{\pm}(x) = C^{(s)}(x) A^{(b/f)}(x) + D^{(s)}(x)C^{(b/f)}(x), \quad
&D_{\pm}(x) = C^{(s)}(x)B^{(b/f)}(x)+D^{(s)}(x)D^{(b/f)}(x).
\end{aligned}
\end{equation}

Now let's apply the algebraic Bethe ansatz to derive the Bethe ansatz equations. Define the pseudo-vacuum state $\ket{\Omega}$ to be the state with zero excitation, i.e. all the spins are pointing up and the number of bosons is zero. It satisfies $C_\pm(x) \ket{\Omega}=0$.
Define the scalar functions $a_\pm (x)$ and $d_\pm(x)$ by
\[
A_\pm(x)|\Omega\rangle=a_\pm(x)|\Omega\rangle,
\qquad
D_\pm(x)|\Omega\rangle=d_\pm(x)|\Omega\rangle .
\]

From now on, when a statement applies to either model, we omit the superscripts and subscripts $\pm$ to simplify the notation, e.g. $B(x) = B_{\pm}(x)$.
Define the Bethe ansatz state to be
\[
|\Psi\rangle=B(x_1)\cdots B(x_k)|\Omega\rangle
\]
with $x_a \neq x_b$ for $a \neq b$. For each \(a=1,\ldots,k\), define the off-diagonal Bethe vector
\[
  \Psia:=B(u)\prod_{b\neq a}B(x_{b})\vac .
\]
Thus, \(\Psia\) is obtained from \(|\Psi\rangle\) by replacing
\(B(x_{a})\) with \(B(u)\). Since the operators \(B(x)\) mutually commute,
the ordering of the factors is immaterial.
Iterating Eq.
\eqref{comADfg} and collecting all terms using \([B(x),B(y)]=0\), we obtain
\begin{align}
  A(u)|\Psi\rangle
  &=a(u)\prod_{b=1}^{k}f_{t}(u,x_{b})\,|\Psi\rangle
  -\sum_{a=1}^{k}g_{t}(u,x_{a})a(x_{a})
  \prod_{b\neq a}f_{t}(x_{a},x_{b})\,\Psia .
  \label{eq:A-action}\\
  D(u)|\Psi\rangle
  &=d(u)\prod_{b=1}^{k}f_{t}(x_{b},u)\,|\Psi\rangle
  +\sum_{a=1}^{k}g_{t}(u,x_{a})d(x_{a})
  \prod_{b\neq a}f_{t}(x_{b},x_{a})\,\Psia .
  \label{eq:D-action}
\end{align}
Therefore
\[
  \trmat(u)|\Psi\rangle
  =\Lambda(u)|\Psi\rangle
  +\sum_{a=1}^{k}\mathcal U_{a}(u)\Psia,
\]
where the diagonal eigenvalue coefficient is
\begin{equation}\label{eigenvalue}
\Lambda(u)=
a(u)\prod_{b=1}^{k}\frac{tu-x_b}{u-x_b}
+
Qd(u)\prod_{b=1}^{k}\frac{u-tx_b}{u-x_b},
\end{equation}
and the unwanted coefficients
\[
  \mathcal U_{a}(u)
  =g_{t}(u,x_{a})
  \left[
  Qd(x_{a})\prod_{b\neq a}f_{t}(x_{b},x_{a})
  -a(x_{a})\prod_{b\neq a}f_{t}(x_{a},x_{b})
  \right].
  \label{eq:unwanted-fg}
\]
From the expressions of $f_t$ and $g_t$ \eqref{f&g}, vanishing of the unwanted coefficients $\mathcal U_{a}(u),~ a=1,\cdots, k,$ leads to the Bethe ansatz equations
\begin{equation}\label{BAE}
\prod_{b\ne a}\frac{tx_a-x_b}{x_a-tx_b}
=
Q\frac{d(x_a)}{a(x_a)}.
\end{equation}
The same equations follow by requiring \(\Lambda(u)\) to have no poles at
the roots. Indeed,
\[
  \operatorname*{Res}_{u=x_{a}}\Lambda(u)
  =\frac{(1-t)x_{a}}{\prod_{b\neq a}(x_{a}-x_{b})}
  \Bigg[
  Qd(x_{a})\prod_{b\neq a}(x_{a}-tx_{b})
  -a(x_{a})\prod_{b\neq a}(tx_{a}-x_{b})
  \Bigg].
\]
Thus,
$\operatorname*{Res}_{u=x_{a}}\Lambda(u)=0$ is equivalent to $\mathcal U_{a}(u)=0$.

The roots of the Bethe equations Eq. \eqref{BAE} are called Bethe roots. At each root, the unwanted terms vanish and the eigenvalue of $\mathfrak{t}(u)$ is given by \eqref{eigenvalue}.

\subsubsection{Positive level: the $q$-boson chain}\label{sec:positive}

For positive level $\ell > 0$, the secondary chain is constructed from the $q$-boson model. Again, we take $t = q^2$ and assume $q$ is not a root of unity.
The $q$-boson algebra is the unital, associative $\mathbb{C}(q)$-algebra generated by $q^{\pm\widehat N}$, $\widehat\phi$, and $\widehat\phi^\dagger$, with relations
\[
q^{\widehat N}q^{-\widehat N}=q^{-\widehat N}q^{\widehat N}=1,
\qquad
q^{\widehat N}\widehat\phi=\widehat\phi q^{\widehat N-1},
\qquad
q^{\widehat N}\widehat\phi^\dagger
=\widehat\phi^\dagger q^{\widehat N+1},
\]
and
\[
\widehat\phi\widehat\phi^\dagger-\widehat\phi^\dagger\widehat\phi
=(1-t)t^{\widehat N},
\qquad
\widehat\phi\widehat\phi^\dagger-t\widehat\phi^\dagger\widehat\phi=1-t.
\]
In particular,
\[
\widehat\phi^\dagger\widehat\phi=1-t^{\widehat N},
\qquad
\widehat\phi\widehat\phi^\dagger=1-t^{\widehat N+1}.
\]
On the Hilbert space with basis $\{|m\rangle~|~m\geq0, m\in \ZZ\}$, we have the following representation of the $q$-boson algebra
\[
q^{\widehat N}|m\rangle=q^m|m\rangle,
\qquad
\widehat\phi^\dagger|m\rangle=(1-t^{m+1})|m+1\rangle,
\qquad
\widehat\phi|m\rangle=|m-1\rangle,
\]
with $\widehat\phi|0\rangle=0$. The integrable $q$-boson chain was shown to encode a deformation of the Verlinde algebra of $\widehat{\mathfrak{sl}}(n)_k$ \cite{Korff:2013rsa}.

The $q$-boson Lax operator in the present convention is
\begin{equation}\label{Laxb}
L^{(b)}(x)=
\begin{pmatrix}
x^{-1}& \widehat\phi^\dagger\\
x^{-1}\widehat\phi& 1
\end{pmatrix}.
\end{equation}
Denote by $\ket{\Uparrow}$ the state with all the spins in the primary chain pointing up.
For $\ell$ boson sites in the secondary chain, denote by $\ket{\emptyset}$ the state with every site in the $\ket{0}$ state, i.e. the number of $q$-bosons is zero. Choose the pseudo-vacuum of the whole system to be
\[
|\Omega\rangle
=|\Uparrow\rangle
\otimes|\emptyset\rangle.
\]
Notice that
\[
C^{(s)}(x) \ket{\Uparrow} = 0,\quad C^{(b)}(x) \ket{\emptyset} = 0.
\]
On account of Eqs. \eqref{Laxs}, \eqref{Laxb} and \eqref{decomABCD},
when acting on $\ket{\Uparrow}$, $L^{(s)}(x/\mu_i)$ contributes $1-x/\mu_i$ to $A_+$ and $1-tx/\mu_i$ to $D_+$. When acting on $\ket{\emptyset}$, $L^{(b)}$ contributes $x^{-1}$ to $A_+$ and $1$ to $D_+$. Hence
\[
A_+(x)|\Omega\rangle=x^{-\ell} P(x)|\Omega\rangle,
\qquad
D_+(x)|\Omega\rangle= P_t(x)|\Omega\rangle,
\]
where
\[
P_t(x)=\prod_{i=1}^{N}\Bigl(1-t\frac{x}{\mu_i}\Bigr),
\qquad
P(x)=P_1(x)=\prod_{i=1}^{N}\Bigl(1-\frac{x}{\mu_i}\Bigr),
\]
so that
\[
a_+(x)=x^{-\ell}P(x),
\qquad
d_+(x)= P_t(x).
\]
Thus the transfer-matrix eigenvalue is
\[
\Lambda_+(u)=
u^{-\ell} P(u)\prod_{b=1}^{k}\frac{tu-x_b}{u-x_b}
+
Q  P_t(u)
\prod_{b=1}^{k}\frac{u-tx_b}{u-x_b},
\]
and the Bethe equations \eqref{BAE} become
\begin{equation}\label{deformedBAE}
Q \,x_a^\ell \,\prod_{b\ne a}\frac{x_a-tx_b}{tx_a-x_b}
=
\frac{P(x_a)}{P_t(x_a)},\qquad a=1,\cdots,k.
\end{equation}
At the five-vertex point $t=q^{2}\to0$,
the Bethe equations reduce to
\begin{equation}\label{BAEpositive}
(-1)^{k-1}Q
x_a^\ell\prod_{b=1}^{k}\frac{x_a}{x_b}
=
P(x_a),
\qquad a=1,\ldots,k.
\end{equation}

\subsubsection{Negative level: the spin-chain factor}\label{sec:negative}

For the negative-level model $\ell < 0$, the secondary chain is also a spin chain with Lax operator defined by
\begin{equation}\label{Laxf}
L^{(f)}(x)=
\begin{pmatrix}
x+q&0&0&0\\
0&tx+q&(t-1)x&0\\
0&1-t&1+qx&0\\
0&0&0&qx+t
\end{pmatrix}.
\end{equation}
With $\sigma^+=|\uparrow\rangle\langle\downarrow|$,
$\sigma^-=|\downarrow\rangle\langle\uparrow|$, and
$n=|\downarrow\rangle\langle\downarrow|$, its operator-valued
$2\times2$ form is
\[
L^{(f)}(x)=
\begin{pmatrix}
x+q-(1-t)x\,n&(t-1)x\,\sigma^-\\
(1-t)\sigma^+&1+qx-(1-t)n
\end{pmatrix}.
\]
For $|\ell|$ spin sites in the secondary chain, choose all of them to be up in the pseudo-vacuum:
\[
|\Omega\rangle
=|\Uparrow\rangle
\otimes|\Uparrow\rangle.
\]
When acting on $\ket{\Omega}$, from Eqs. \eqref{decomABCD}, \eqref{Laxs} and \eqref{Laxf}, each primary site contributes $1-x/\mu_i$ to $A_-$ and $1-tx/\mu_i$ to $D_-$, while each secondary site contributes $x+q$ and $1+qx$, respectively to $A_-$ and $D_-$. Therefore
\[
A_-(x)|\Omega\rangle=(x+q)^{|\ell|} P(x)|\Omega\rangle,
\qquad
D_-(x)|\Omega\rangle=(1+qx)^{|\ell|} P_t(x)|\Omega\rangle,
\]
and
\[
a_-(x)=(x+q)^{|\ell|} P(x),
\qquad
d_-(x)=(1+qx)^{|\ell|} P_t(x).
\]
Consequently the eigenvalue reads
\[
\Lambda_-(u)=
(u+q)^{|\ell|} P(u)\prod_{b=1}^{k}\frac{tu-x_b}{u-x_b}
+
Q(1+qu)^{|\ell|} P_t(u)
\prod_{b=1}^{k}\frac{u-tx_b}{u-x_b},
\]
and the Bethe equations are
\[
\prod_{b\ne a}\frac{tx_a-x_b}{x_a-tx_b}
=
Q\left(\frac{1+qx_a}{x_a+q}\right)^{|\ell|}
\frac{P_t(x_a)}{P(x_a)},
\qquad a=1,\ldots,k.
\]
At the five-vertex point $t=q^{2}\to0$, the BAE reduce to
\begin{equation}\label{BAEnegative}
(-1)^{k-1}Q x_a^{\ell}\prod_{b=1}^{k}\frac{x_a}{x_b}=P(x_a),
\qquad a=1,\ldots,k.
\end{equation}
Therefore, combining Eq. \eqref{BAEpositive} and Eq. \eqref{BAEnegative}, the Bethe equations in the $t\rightarrow0$ limit are given by
\begin{equation}\label{BAEs}
\prod_{i=1}^{N}\Bigl(1-\frac{x_a}{\mu_i}\Bigr)=(-1)^{k-1}Q
x_a^\ell\prod_{b=1}^{k}\frac{x_a}{x_b},\quad a=1,\cdots,k,
\end{equation}
for all $\ell \in \ZZ$.

We interpret the Bethe roots $x_1,\ldots,x_k$ as the exponentials of the Chern roots of the tautological bundle $\mathcal S$ in $K(\Gr(k,N))$, 
which satisfy $x_a \neq x_b$ for $a \neq b$.
It was shown in \cite{Huq-Kuruvilla:2025nlf} that the BAE \eqref{BAEs} are exactly the symbol of the difference equations annihilating the abelianized $I$-function. Moreover, the algebra of the difference operators is equivalent to the Wilson loop algebra of the 3d CS-matter theory for Grassmannians in certain limit \cite{Jockers:2019lwe}. Therefore, it is natural to conjecture that these Bethe equations, upon Weyl symmetrization, generate the ideal of relations of $QK^\ell_T(\Gr(k,N))$ when the level is in the geometric window \cite[Conjecture 4.1]{Huq-Kuruvilla:2025nlf}. We will show in Sec. \ref{sec:CSM} that the Bethe algebra of a subsector of our integrable system coincides with the Wilson loop algebra of the 3d CS-matter theory corresponding to $QK^\ell_T(\Gr(k,N))$ with an appropriate choice of the CS levels.
From now on, we will restrict to the geometric window $-k < \ell \leq N-k+1$, within which the $I$-function is equal to the $J$-function and the equations \eqref{BAEs} have  ${N \choose k}$ regular Weyl orbits of solutions, i.e. there are no additional topological vacua in the corresponding 3d field theory \cite{Closset:2023jiq}.

\begin{remark}\label{remarkVerlinde}
Notice that in the special case $Q=1, N=0, \ell >0$, Eq. \eqref{BAEs} gives rise to the ring relations of the Verlinde algebra of $\widehat{\mathfrak{sl}}(\ell)_k$ upon symmetrization with respect to $x_a$ \cite{KORFF2010200}. Eq. \eqref{deformedBAE} gives rise to the ring relations of a deformation of the Verlinde algebra \cite{Korff:2013rsa}.
\end{remark}

\begin{remark}\label{remarkCoho}
If we make the following change of variables in Eq. \eqref{BAEs}
\[
x_a = 1+\beta \sigma_a, \quad \mu_i=1+\beta t_i, \quad Q = (-\beta)^N \mathfrak q,
\]
then it is easy to see that the $\ell = 0$ case is the model studied in \cite{Gorbounov:2014bra, Ueda:2019qhg} with $t_1,\cdots,t_N$ being the equivariant parameters and $\mathfrak q$ being the Novikov variable. It was shown in \cite{Gorbounov:2014bra} that when $\beta =-1$, this model gives rise to the quantum K-theory of Grassmannians without level structure. If we take the $\beta \rightarrow 0$ limit, then (for any $\ell$) we get
\[
\prod_{i=1}^N (\sigma_a - t_i) = (-1)^{k-1} \mathfrak q,\quad a=1,\cdots,k,
\]
which are the generating relations for the equivariant quantum cohomology of $\Gr(k,N)$. In this case, $\sigma_1,\cdots,\sigma_k$ are interpreted as the Chern roots of $\mathcal S$ in the cohomology ring. This recovers the $\beta \rightarrow 0$ limit of the model studied in \cite{Gorbounov:2014bra, Ueda:2019qhg}.
\end{remark}

\subsubsection{Grassmann duality}\label{sec:duality}

The Grassmannian $\Gr(k,N)$ is isomorphic to the dual Grassmannian $\Gr(N-k,N)$ via the map sending a $k$-dimensional subspace $V \subset \mathbb{C}^N$ to $(\mathbb{C}^N/V)^* \subset (\mathbb{C}^N)^*$. This isomorphism induces an isomorphism between $QK_T^\ell(\Gr(k,N))$ and $QK_T^{-\ell}(\Gr(N-k,N))$ with twistings given by $\det^{-\ell} \mathcal S$ and $\det^\ell \mathcal S^\vee$ respectively, where $\mathcal S^\vee$ is the dual of $\mathcal S$. This is realized by sending the symmetric polynomials in the Chern roots $x_a$ to the symmetric polynomials in the dual Chern roots $\check{x}_a^{-1}$, and identifying $\check{Q} = Q^{-1}$, $\check{\mu}_i = \mu_{N+1-i}^{-1}$.

This duality can be seen from the integrable system we just constructed as well. For $\ell = 0$, this is just the isomorphism between the $k$-excitation sector and the $(N-k)$-excitation sector, a manifestation of the $\ZZ_2$ symmetry that flips all spins. For $\ell>0$, the BAE \eqref{BAEpositive} for the $k$-excitation sector of the spin-boson model is dual to
\begin{equation}\label{BAEdual}
\prod_{i=1}^N \left( 1-\frac{\check{\mu}_i}{\check{x}_a} \right)^{-1} = (-1)^{N-k-1} \check{Q}\, \check{x}_a^{-\ell} \prod_{b=1}^{N-k} \left( \frac{\check{x}_a}{\check{x}_b} \right), \qquad a=1,\cdots,N-k
\end{equation}
which is the BAE of the $(N-k)$-excitation sector of the negative-level spin-spin model. Similarly, for $\ell<0$, the BAE \eqref{BAEnegative} is dual to \eqref{BAEdual} with $\ell$ replaced by $-\ell$, which is the BAE of the $(N-k)$-excitation sector of the positive-level spin-boson model. Notice that to ensure the duality, we need the levels of both models to be in the geometric window.

\subsection{The Frobenius algebra and TQFT structure}\label{sec:TQFT}

In this section, we define the Frobenius algebra and TQFT structure of the integrable system described in Sec. \ref{sec:ABA}. Let $\mathcal A_{k,n}$ be the set of partitions in the $k \times n$ rectangle, i.e.
\[
\mathcal A_{k,n} = \{\lambda = (\lambda_1,\cdots,\lambda_k) \in \ZZ^k ~|~n \geq \lambda_1 \geq \lambda_2 \geq \cdots \geq \lambda_k \geq 0\}.
\]
When the level is in the geometric window $-k < \ell \leq N-k+1$ and the inhomogeneous parameters are generic,
the Bethe equations \eqref{BAEs}
have ${N \choose k}$ distinct solutions labelled by partitions $\lambda \in A_{k,N-k}$:
\[
\bm{x}_\lambda = (x_{\lambda_k+1}, \cdots,x_{\lambda_2+k-1},x_{\lambda_1+k}),
\]
where
\[
x_s = \mu_s +(-1)^{k}\,  \mu_s^{\ell+1} \prod_{j \in I_\lambda,~j \neq s} \frac{\mu_s}{\mu_j}\,  \prod_{{i=1 \atop i\neq s}}^N\left( 1-\frac{\mu_s}{\mu_i} \right)^{-1} \, Q+ O(Q^2), 
\]
with $s \in I_\lambda := \{ \lambda_1+k, \lambda_2+k-1, \cdots, \lambda_k+1 \}$.
For $\bm{x} = (x_1,\cdots,x_k)$, define $\ket{B(\bm{x})} = B(x_{1})\cdots B(x_{k})|\Omega\rangle$. 
One can also define the dual Bethe states as $\bra{B(\bm{x})} = \bra{\Omega} C(x_1) \cdots C(x_k)$ and the square norm $n(\bm{x}) = \bk{B(\bm{x})}{B(\bm{x})}$. We normalize the Bethe
states corresponding to the Bethe roots as
\begin{equation}\label{eq:Blambda}
|B_{\lambda}\rangle=\frac{1}{n(\bm{x}_\lambda)}\,|B(\bx_\lambda)\rangle, \qquad \bra{B_\lambda} = \frac{1}{n(\bm{x}_\lambda)}\,\bra{B(\bm{x}_\lambda)}.
\end{equation}

We now describe the algebra generated by the Bethe states as a commutative Frobenius algebra and summarize the associated two-dimensional TQFT. This construction follows \cite{Gorbounov:2014bra, Ueda:2019qhg} and generalizes it to cases with level structure. We specialize to the five-vertex point $t=0$. The gluing argument itself uses only semisimplicity and nondegeneracy of the Bethe pairing, and therefore also applies at generic $t$ whenever these conditions hold.

\subsubsection{The physical Bethe Hilbert space}
The configurations of the $N$-site primary spin chain can be described by partitions in $\mathcal A_{k,N-k}$. Given such a partition $\lambda$, the string of integers $(\lambda_k+1,\lambda_{k-1}+2,\cdots,\lambda_1+k)$ specifies the locations of the flipped spins relative to the state $\ket{\Uparrow}$. Define the state with the configuration corresponding to $\lambda$ by $\ket{\lambda}$. Thus, the Hilbert space of the $k$-excitation sector of the primary chain is
\begin{equation}
\mathcal H^{(s)}_k
=\operatorname{Span}_{\mathbb C}
\{|\lambda\rangle:\lambda\in\mathcal A_{k,N-k}\}
\end{equation}
with $\dim\mathcal H^{(s)}_k=\binom N k$ and the inner product given by
$\langle\lambda|\mu\rangle=\delta_{\lambda\mu}$. The total Hilbert space of the primary chain is
\[\mathcal H^{(s)}=\bigoplus_{k=0}^{N}\mathcal H^{(s)}_k.\]

For the positive-level model, the Hilbert space of the $q$-boson chain is graded by the number of bosons,
\[
\mathcal H^{(b)}=\bigoplus_{r\geq0}\mathcal H^{(b)}_r .
\]
A basis vector of $\mathcal H^{(b)}_r$ can be labelled by a partition
$\rho=(\rho_1,\ldots,\rho_r) \in \mathcal A_{r,\ell-1}$, where the number of $q$-bosons at the $(i+1)$-th site is $\#\{1\leq a \leq r:\rho_a=i\}$ for $0 \leq i \leq \ell-1$.  For the negative-level model, the secondary chain is a spin chain with $|\ell|$ sites and the configurations of the $r$-excitation sector can be labelled by partitions $\lambda \in \mathcal{A}_{r,|\ell|-r}$ as for the primary spin chain. The Hilbert space is then
\[
\mathcal H^{(f)}=\bigoplus_{r=0}^{|\ell|}\mathcal H^{(f)}_r,
\qquad
\mathcal H^{(f)}_r
=\operatorname{Span}_{\mathbb C}
\{\ket\lambda~|~\lambda\in\mathcal A_{r,|\ell|-r}\}.
\]
In either case the full space and its total $k$-excitation sector are
\begin{equation}
\mathcal H=\mathcal H^{(s)}\otimes\mathcal H^{(b/f)} = \bigoplus_{k \geq 0} \mathcal{H}_k,
\qquad
\mathcal H_k=\bigoplus_{i+j=k}
\mathcal H^{(s)}_i\otimes\mathcal H^{(b/f)}_j .
\end{equation}
Since the operator $B(x)=B_\pm(x)$ raises the total excitation number by one, we have
$|B(\bm x)\rangle
\in\mathcal H_k.$

Define $|\lambda\rangle_s =\ket{\lambda} \otimes \ket{\emptyset}$ for $\ell > 0$ and $|\lambda\rangle_s =\ket{\lambda} \otimes \ket{\Uparrow}$ for $\ell < 0$. The projection operator onto the subspace $\mathcal H^{(s)}_k \otimes \mathcal H^{(b/f)}_0$ is given by
\begin{equation}
\widehat{P}^{(s)}_k
=\sum_{\lambda\in\mathcal A_{k,N-k}}
|\lambda\rangle_{s\,s}\langle\lambda|.
\end{equation}

\subsubsection{The Frobenius algebra}\label{sec:FA}

Assume the inhomogeneous parameters are generic so the on-shell Bethe roots satisfy $x_a \neq x_b$ for $a \neq b$, and the transfer-matrix eigenvalues are non-degenerate. Let $\mathcal H'_k$ be the subspace of $\mathcal H_k$ spanned by the on-shell Bethe states:
\begin{equation}
\mathcal H'_k = \mathrm{span} \{ \ket{B_\lambda} ~|~\lambda \in \mathcal A_{k,N-k} \},
\end{equation}
where $\ket{B_\lambda}$ is defined by Eq. \eqref{eq:Blambda}.
For generic parameters, orthogonality of eigenstates corresponding to different eigenvalues of the transfer matrix implies
\[
\langle B_\nu|B_\rho\rangle
=\frac{\delta_{\nu\rho}}{n(\bm x_\nu)}.
\]
As in \cite{Gorbounov:2014bra}, we can define a Frobenius structure on $\mathcal{H}'_k$ as follows:
\begin{equation}\label{frob0}
\ket {B_\nu} * \ket{B_\rho}=\delta_{\nu\rho}\ket{B_\nu},
\qquad
\eta(\ket {B_\nu},\ket{B_\rho})
=\frac{\delta_{\nu\rho}}{n(\bm x_\nu)},
\qquad
\bm 1=\sum_{\nu\in\mathcal A_{k,N-k}}\ket{B_\nu},
\end{equation}
where $*, \eta, \bm 1$ are the product, bilinear pairing and identity respectively.
Thus the $\ket{B_\nu}$'s are orthogonal idempotents, $\eta$ is nondegenerate and satisfies
$\eta(a * b,c)=\eta(a,b * c)$. 

Now we describe how to define a Frobenius algebra on $\mathcal H^{(s)}_k$. Because $B(x) = A^{(s)}(x) B^{(b/f)}(x) + B^{(s)}(x) D^{(b/f)}(x)$ and $B^{(b/f)}$ adds the excitation number of $\mathcal{H}^{(b/f)}$ by one, the inner product $_s\bk{\lambda}{B(\bm{x})}$ receives contributions only from the term $B^{(s)}(x_i) D^{(b/f)}(x_i)$ in each $B(x_i)$ for $\lambda \in \mathcal A_{k,N-k}$. Therefore,
\begin{equation}\label{rightpair}
\begin{aligned}
&_s\bk{\lambda}{B(\bm{x})}= \,_s\langle\lambda|\widehat{P}^{(s)}_k|B(\bm x)\rangle\\ = &_s\bra{\lambda} B^{(s)}(x_1) \cdots B^{(s)}(x_k) D^{(b/f)}(x_1) \cdots D^{(b/f)}(x_k) \ket{\Omega}\\
=&_s\bra{\lambda} B^{(s)}(x_1) \cdots B^{(s)}(x_k)\ket{\Omega},
\end{aligned}
\end{equation}
where in the last step we used the fact that $D^{(b/f)}(x) \ket{\Omega} = \ket{\Omega}$. Similarly,
\begin{equation}\label{leftpair}
\bk{B(\bm{x})}{\lambda}_s = \bra{\Omega} C^{(s)}(x_1) \cdots C^{(s)}(x_k)\ket{\lambda}_s.
\end{equation}

To pass between the Bethe and spin bases, define
\[
\Lambda=\left(1-\frac1{\mu_1},\ldots,1-\frac1{\mu_N}\right),
\quad
\Lambda'=\left(1-\frac1{\mu_N},\ldots,1-\frac1{\mu_1}\right),\quad
\Pi(\bm x)=\prod_{a=1}^{k}x_a,
\]
and, for $\lambda\in\mathcal A_{k,N-k}$,
\[
\qquad
\Pi(\mu_\lambda)=\prod_{a=1}^{k}\mu_{\lambda_a+k+1-a},
\qquad
\lambda^\vee_a=N-k-\lambda_{k+1-a}.
\]
Let $G_{\lambda}(\bm{x}|\Lambda)$ be the factorial Grothendieck polynomial with $k$ variables indexed by $\lambda$:
\begin{equation}
G_{\lambda}(\bm{u}|\Lambda) = \frac{\det_{1\leq a,b\leq k} \left[ (u_b|\Lambda)^{\lambda_a+k-a}(1-u_b) \right]}{\det_{1\leq a,b\leq k}[u_b^{k-a}]},
\end{equation}
where $\bm u = (u_1,\cdots,u_k)$ and $(u_b|\Lambda)^r = \prod_{i=1}^r (u_b + \Lambda_i-u_b \Lambda_i)$.
The right and left wave functions are defined as
\[
\begin{aligned}
f_\lambda(\bm x|\Lambda)
&:=G_\lambda(1-x_1,\ldots,1-x_k|\Lambda),\\
\widetilde f_\lambda(\bm x|\Lambda)
&:=\frac{\Pi(\bm x)}{\Pi(\mu_\lambda)}
G_{\lambda^\vee}(1-x_1,\ldots,1-x_k|\Lambda').
\end{aligned}
\]
From \cite[Corollary~4.11]{Gorbounov:2014bra}, we have the orthogonality identity
\begin{equation}\label{orthogonal}
\sum_{\nu\in\mathcal A_{k,N-k}}
\frac{f_\lambda(\bm x_\nu|\Lambda)
\widetilde f_\mu(\bm x_\nu|\Lambda)}{n(\bm x_\nu)}
=\delta_{\lambda\mu}
\end{equation}
and the completeness identity
\begin{equation}\label{complete}
\sum_{\lambda\in\mathcal A_{k,N-k}}
\frac{f_\lambda(\bm x_\nu|\Lambda)
\widetilde f_\lambda(\bm x_\rho|\Lambda)}{n(\bm x_\rho)}
=\delta_{\nu\rho}.
\end{equation}
Then Eqs. \eqref{rightpair}, \eqref{leftpair} and \cite[Proposition 4.3]{Gorbounov:2014bra} give\footnote{Our convention differs from \cite{Gorbounov:2014bra} by a change of variables: $x_a = 1-y_a$, $\mu_i = 1-t_i$, where $y_a, t_i$ are the variables and parameters used in \cite{Gorbounov:2014bra}, and we are taking the $\beta$ parameter of \cite{Gorbounov:2014bra} to be $-1$, which is the point corresponding to the quantum K-theory of Grassmannians.}
\[
_s\langle\lambda|B(\bm x)\rangle
=\widetilde f_\lambda(\bm x|\Lambda),
\qquad
\langle B(\bm x)|\lambda\rangle_s
=f_\lambda(\bm x|\Lambda).
\]
Consequently, for the normalized on-shell states,
\begin{equation}\label{eq:pairing}
_s\langle\lambda|B_\nu\rangle
=\frac{\widetilde f_\lambda(\bm x_\nu|\Lambda)}{n(\bm x_\nu)},
\qquad
\langle B_\nu|\lambda\rangle_s
=\frac{f_\lambda(\bm x_\nu|\Lambda)}{n(\bm x_\nu)}.
\end{equation}
Let $\widehat{P}'_k$ be the projection operator onto $\mathcal H'_k$:
\[
\widehat{P}'_k
:=\sum_{\nu\in\mathcal A_{k,N-k}}
n(\bm x_\nu)|B_\nu\rangle\langle B_\nu|.
\]
It follows from Eq. \eqref{eq:pairing} that
\[
\widehat{P}'_k|\lambda\rangle_s
=\sum_{\nu \in \mathcal A_{k,N-k}} f_\lambda(\bm x_\nu|\Lambda)|B_\nu\rangle,
\qquad
\widehat{P}^{(s)}_k|B_\nu\rangle
=\sum_{\sigma \in \mathcal A_{k,N-k}}
\frac{\widetilde f_\sigma(\bm x_\nu|\Lambda)}{n(\bm x_\nu)}
|\sigma\rangle_s .
\]

The Frobenius product on $\mathcal{H}^{(s)}_k$ is obtained by transporting the idempotent product and then projecting back:
\begin{equation}
|\lambda\rangle_s\star|\mu\rangle_s
:=\hat{P}^{(s)}_k\!\left(
(\hat{P}'_k|\lambda\rangle_s)
*(\hat{P}'_k|\mu\rangle_s)\right),
\end{equation}
where $*$ is the product defined in Eq. \eqref{frob0}.
The pairing is defined as
\[
\eta(|\lambda\rangle_s,|\mu\rangle_s)
:=\eta(\hat{P}'_k|\lambda\rangle_s,
\hat{P}'_k|\mu\rangle_s).
\]
Using Eq. \eqref{eq:pairing} and $\ket {B_\nu} * \ket{B_\rho} =\delta_{\nu\rho} \ket{B_\nu}$, we obtain
\[
|\lambda\rangle_s\star|\mu\rangle_s
=\hat{P}^{(s)}_k\left(
\sum_{\nu \in \mathcal{A}_{k,N-k}} f_\lambda(\bm x_\nu|\Lambda)
f_\mu(\bm x_\nu|\Lambda)\ket{B_\nu}\right)=\sum_{\sigma \in \mathcal{A}_{k,N-k}} C_{\lambda\mu}{}^{\sigma}|\sigma\rangle_s ,
\]
where the structure constants read
\begin{equation}\label{structureconstant}
C_{\lambda\mu}{}^{\sigma}
=\sum_{\nu\in\mathcal A_{k,N-k}}
\frac{f_\lambda(\bm x_\nu|\Lambda)
f_\mu(\bm x_\nu|\Lambda)
\widetilde f_\sigma(\bm x_\nu|\Lambda)}{n(\bm x_\nu)}.
\end{equation}
Similarly, the pairing in the spin basis is
\begin{equation}\label{2pt}
\eta_{\lambda\mu}:=\eta(|\lambda\rangle_s,|\mu\rangle_s)
=\sum_{\nu\in\mathcal A_{k,N-k}}
\frac{f_\lambda(\bm x_\nu|\Lambda)
f_\mu(\bm x_\nu|\Lambda)}{n(\bm x_\nu)}.
\end{equation}
The product is commutative and associative, and the pairing is nondegenerate by completeness of the Bethe basis.  Notice that 
the level enters Eqs. \eqref{structureconstant} and \eqref{2pt} through the Bethe roots and the square norms.

\begin{remark}
The above construction of the Frobenius algebra makes sense only when the level is in the geometric window, i.e. $-k < \ell \leq N-k+1$. Otherwise, there will be additional Bethe roots and $\dim \mathcal H'_k \neq \dim \mathcal H^{(s)}_k$.
\end{remark}

\begin{remark}
When $\ell = 0$, we have $\mathcal{H}_k' = \mathcal H_k^{(s)}$, which is just the Hilbert space of the whole system. The Frobenius algebra coincides with the one defined in \cite{Gorbounov:2014bra}.
\end{remark}

\subsubsection{The TQFT structure}

A TQFT structure can be defined on the Hilbert space $\mathcal H^{(s)}_k$ following \cite{Ueda:2019qhg}. We will define the correlation functions on an arbitrary Riemann surface.
First, define the genus-zero two- and three-point functions by
\begin{equation}
C^{(0)}_{\lambda\mu}=\eta_{\lambda\mu},
\qquad
C^{(0)}_{\lambda\mu\nu}
:=\eta(|\lambda\rangle,|\mu\rangle\star|\nu\rangle)
=\sum_{\rho \in \mathcal A_{k,N-k}}\eta_{\lambda\rho}C_{\mu\nu}{}^{\rho}.
\end{equation}
Due to the orthogonality relation \eqref{orthogonal}, the expressions of the structure constants \eqref{structureconstant} and the pairing \eqref{2pt} imply
\[
C^{(0)}_{\lambda\mu\nu}
=\sum_{\sigma\in\mathcal A_{k,N-k}}
\frac{f_\lambda(\bm x_\sigma|\Lambda)
f_\mu(\bm x_\sigma|\Lambda)
f_\nu(\bm x_\sigma|\Lambda)}{n(\bm x_\sigma)}.
\]
This is the analog of the three-point function in \cite[Eq.~(2.38)]{Ueda:2019qhg}.  It is symmetric in all three indices and, because $f_\emptyset=1$, satisfies
$C^{(0)}_{\emptyset\mu\nu}=\eta_{\mu\nu}$.

To obtain higher-point functions, let $\eta^{\lambda\mu}$ be the inverse pairing,
\[
\sum_{\rho \in \mathcal A_{k,N-k}}\eta_{\lambda\rho}\eta^{\rho\mu}=\delta_\lambda{}^\mu .
\]
Raising the third index of a three-point function gives precisely a structure constant:
\[
\sum_{\nu \in \mathcal A_{k,N-k}} C^{(0)}_{\lambda\mu\nu}\eta^{\nu\rho}
=C_{\lambda\mu}{}^{\rho}.
\]
In the TQFT description, the product is a pair of pants, $\eta$ is an annulus with two incoming boundaries and $\eta^{-1}$ is an annulus with two outgoing boundaries.  Contracting an upper and a lower index glues the corresponding boundaries. See \cite[Sec. 2.2]{Ueda:2019qhg} for more details. A sphere with $n$ insertions can be decomposed into $n-2$ pairs of pants:
\begin{equation}
C^{(0)}_{\lambda_1\cdots\lambda_n}
=\sum_{\substack{\nu_1,\nu_2,\cdots,\nu_{n-2}}}
C_{\lambda_1\lambda_2}{}^{\nu_1} C_{\nu_1\lambda_3}{}^{\nu_2}C_{\nu_2\lambda_4}{}^{\nu_3}\cdots C_{\nu_{n-3}\lambda_{n-1}}{}^{\nu_{n-2}} \eta_{\nu_{n-2}\lambda_{n}},
\qquad n\geq4 .
\end{equation}
Every internal contraction can be evaluated using the completeness identity \eqref{complete}. An internal gluing therefore forces the two adjacent three-point blocks to share the same Bethe root and supplies one factor $n(\bm x_\nu)$.  This cancels one of the two inverse-norm factors.  After all $n-2$ gluings, only one inverse norm remains:
\begin{equation}\label{genus0}
C^{(0)}_{\lambda_1\cdots\lambda_n}
=\sum_{\sigma\in\mathcal A_{k,N-k}}
\frac{\prod_{i=1}^{n}f_{\lambda_i}(\bm x_\sigma|\Lambda)}
{n(\bm x_\sigma)}.
\end{equation}

One can also generalize the definition to genus-$g$ correlation functions by adding handles.
More explicitly, adding a handle to a surface means adding two boundaries and contracting them with $\eta^{-1}$:
\[
C^{(g+1)}_{\lambda_1\cdots\lambda_n}
=\sum_{\rho,\sigma \in \mathcal A_{k,N-k}}
C^{(g)}_{\lambda_1\cdots\lambda_n\rho\sigma}
\eta^{\rho\sigma}.
\]
Iterating this operation starting from genus zero yields
\[
C^{(g)}_{\lambda_1\cdots\lambda_n}
=\sum_{\substack{\rho_1,\sigma_1,\ldots,\rho_g,\sigma_g}}
C^{(0)}_{\lambda_1\cdots\lambda_n\rho_1\sigma_1\cdots\rho_g\sigma_g}
\prod_{j=1}^{g}\eta^{\rho_j\sigma_j}.
\]
In the Bethe basis, each pair $(\rho_j,\sigma_j)$ contributes one factor $n(\bm x_\nu)$.  Starting with the genus-zero inverse norm and performing $g$ handle contractions therefore produces $n(\bm x_\nu)^{g-1}$.  
Hence the genus-$g$, $n$-point correlation function is
\begin{equation}\label{genusg}
C^{(g)}_{\lambda_1\cdots\lambda_n}
=\sum_{\sigma\in\mathcal A_{k,N-k}}
\left(\prod_{i=1}^{n}f_{\lambda_i}(\bm x_\sigma|\Lambda)\right)
n(\bm x_\sigma)^{g-1}.
\end{equation}
For $n=0$, the empty product is $1$ and the correlation function becomes the partition function:
\begin{equation}\label{partitionfunction}
Z_g=C^{(g)}=\sum_{\sigma\in\mathcal A_{k,N-k}}n(\bm x_\sigma)^{g-1}.
\end{equation}

Finally, the formula is compatible with arbitrary gluing.  If two surfaces of genera $g_1$ and $g_2$ are joined along one pair of boundaries, then
\[
C^{(g_1+g_2)}_{\lambda_1\cdots\lambda_m\mu_1\cdots\mu_n}
=\sum_{\rho,\sigma \in \mathcal A_{k,N-k}}
C^{(g_1)}_{\lambda_1\cdots\lambda_m\rho}
\eta^{\rho\sigma}
C^{(g_2)}_{\sigma\mu_1\cdots\mu_n},
\]
because the contraction again supplies $n(\bm x_\nu)$ and forces the two sums to have the same Bethe root.  

\subsection{Determinant formula of the on-shell square norm}
\label{sec:determinant-square-norm}
In this subsection, we apply the Izergin-Korepin method \cite{Korepin1982} to derive the determinant formula for the on-shell square norm $n(\bm{x})$, which depends on the level structure.
The same method was used in \cite{Ueda:2019qhg} in the case $\ell = 0$. Throughout this
subsection we specialize to the five-vertex point $t=0$.


Let $\bm{x}=(x_{1},\ldots,x_{k})$ and
$\bm{y}=(y_{1},\ldots,y_{k})$.  Define the scalar product
\begin{equation}
S_{k}(\bm{x}\mid\bm{y})
=
\langle\Omega|
\prod_{a=1}^{k}C(x_{a})
\prod_{b=1}^{k}B(y_{b})
|\Omega\rangle .
\label{eq:scalar-product-definition}
\end{equation}
The vacuum eigenvalues are
\[
A(x)|\Omega\rangle=a(x)|\Omega\rangle,
\qquad
D(x)|\Omega\rangle=d(x)|\Omega\rangle .
\label{eq:vacuum-eigenvalues}
\]
When $t=0$, the operators $A(x), B(x), C(x), D(x)$ satisfy
\begin{align}
A(x)B(y)
&=f(x,y)B(y)A(x)-g(x,y)B(x)A(y),
\label{eq:AB-commutation}\\
D(x)B(y)
&=f(y,x)B(y)D(x)+g(x,y)B(x)D(y),
\label{eq:DB-commutation}\\
C(x)B(y)
&=g(x,y)\bigl[A(x)D(y)-A(y)D(x)\bigr],
\label{eq:CB-commutation}
\end{align}
where
\begin{equation}
f(x,y)=g(x,y)=\frac{y}{y-x}.
\label{eq:five-vertex-f-g}
\end{equation}
from Eq. \eqref{f&g}.
We also have
\begin{equation}
C(x)C(y)=C(y)C(x),
\qquad
B(x)B(y)=B(y)B(x).
\label{eq:BB-CC-commutation}
\end{equation}

For partitions
\[
\{1,\ldots,k\}
=\alpha\cup\bar{\alpha}
=\gamma\cup\bar{\gamma},
\qquad
|\alpha|=|\gamma|=m,
\label{eq:index-partitions}
\]
denote by $\bm x_\gamma$ the set of variables $\{ x_a ~|~a \in \gamma \}$ and similarly for $\bm y_\alpha, \bm y_{\bar{\alpha}}$ and $\bm x_{\bar{\alpha}}$.
The general scalar-product formula obtained from the commutation relations is
\begin{equation}
S_{k}(\bm{x}\mid\bm{y})
=\sum_{\substack{\alpha\cup\bar{\alpha},\;\gamma\cup\bar{\gamma}\\
|\alpha|=|\gamma|}}
\left(
\prod_{i\in\gamma}a(x_{i})
\prod_{j\in\bar{\gamma}}d(x_{j})
\prod_{j\in\bar{\alpha}}a(y_{j})
\prod_{i\in\alpha}d(y_{i})
\right)\,
K_{k}\bigl(
\bm{x}_{\gamma},\bm{x}_{\bar{\gamma}}
\mid
\bm{y}_{\alpha},\bm{y}_{\bar{\alpha}}
\bigr).
\label{eq:general-scalar-product}
\end{equation}
Here $K_{k}$ depends only on the commutation relations.  Its two extreme
components are
\begin{align}
K_{k}(\bm{x}\mid\bm{y})
&=K_{k}\bigl(
\bm{x}_{\gamma},\bm{x}_{\bar{\gamma}}=\varnothing
\mid
\bm{y}_{\alpha},\bm{y}_{\bar{\alpha}}=\varnothing
\bigr),
\label{eq:K-extreme-definition}\\
\overline{K}_{k}(\bm{x}\mid\bm{y})
&=K_{k}\bigl(
\bm{x}_{\gamma}=\varnothing,\bm{x}_{\bar{\gamma}}
\mid
\bm{y}_{\alpha}=\varnothing,\bm{y}_{\bar{\alpha}}
\bigr).
\label{eq:Kbar-extreme-definition}
\end{align}

\subsubsection{Factorization and recursive relations}

Moving the $A$-operators to the left and the $D$-operators to the right gives
\begin{equation}
K_{k}\bigl(
\bm{x}_{\gamma},\bm{x}_{\bar{\gamma}}
\mid
\bm{y}_{\alpha},\bm{y}_{\bar{\alpha}}
\bigr)
=
\prod_{\substack{i\in\gamma\\j\in\bar{\gamma}}}f(x_{i},x_{j})
\prod_{\substack{i\in\alpha\\j\in\bar{\alpha}}}f(y_{j},y_{i})\,
K_{m}(\bm{x}_{\gamma}\mid\bm{y}_{\alpha})\,
\overline{K}_{k-m}
(\bm{x}_{\bar{\gamma}}\mid\bm{y}_{\bar{\alpha}}).
\label{eq:kernel-factorization}
\end{equation}
The scalar factors arise by isolating the term containing the operators
$A(x_{i})$ for $i\in\gamma$ and $D(y_{i})$ for $i\in\alpha$.  Moving these
operators through the remaining $C$- and $B$-operators and using their vacuum
eigenvalues gives the displayed products.

From
\[
C(x_{k})\prod_{j=1}^{k}B(y_{j})|\Omega\rangle
=
\sum_{\ell=1}^{k}
a(x_{k})d(y_{\ell})g(x_{k},y_{\ell})
\left(
\prod_{j\neq\ell}f(x_{k},y_{j})f(y_{j},y_{\ell})
\right)\,
\prod_{j\neq\ell}B(y_{j})|\Omega\rangle+\cdots ,
\label{eq:C-through-B-recurrence}
\]
where the omitted terms do not contribute to $K_{k}$, we obtain the recursive relation
\begin{equation}
K_{k}(\bm{x}\mid\bm{y})
=
\sum_{\ell=1}^{k}g(x_{k},y_{\ell})
\left(
\prod_{j\neq\ell}f(x_{k},y_{j})f(y_{j},y_{\ell})
\right)\,
K_{k-1}
(\bm{x}\setminus\{x_{k}\}\mid
 \bm{y}\setminus\{y_{\ell}\}).
\label{eq:K-recurrence}
\end{equation}
Similarly, the term proportional to $a(y_{\ell})d(x_{k})$ yields
\begin{equation}
\overline{K}_{k}(\bm{x}\mid\bm{y})
=-
\sum_{\ell=1}^{k}g(x_{k},y_{\ell})
\left(
\prod_{j\neq\ell}f(y_{j},x_{k})f(y_{\ell},y_{j})
\right)\,
\overline{K}_{k-1}
(\bm{x}\setminus\{x_{k}\}\mid
 \bm{y}\setminus\{y_{\ell}\}).
\label{eq:Kbar-recurrence}
\end{equation}
From Eq. \eqref{eq:general-scalar-product} and the commutation relation \eqref{eq:CB-commutation}, the initial conditions of the recursive relations are
\begin{equation}
K_{1}(x\mid y)=g(x,y),
\qquad
\overline{K}_{1}(x\mid y)=-g(x,y).
\label{eq:kernel-initial-conditions}
\end{equation}

\subsubsection{Solution of the recursive relations}

The recursive relations
\eqref{eq:K-recurrence}--\eqref{eq:kernel-initial-conditions}, with
\eqref{eq:five-vertex-f-g}, are solved by
\begin{equation}
K_{k}(\bm{x}\mid\bm{y})
=
\frac{\prod_{a=1}^{k}y_{a}^{k}}
{\prod_{a,b=1}^{k}(y_{b}-x_{a})},
\label{eq:K-solution}
\end{equation}
and
\begin{equation}
\overline{K}_{k}(\bm{x}\mid\bm{y})
=
\frac{\prod_{a=1}^{k}x_{a}^{k-1}y_{a}}
{\prod_{a,b=1}^{k}(x_{a}-y_{b})}.
\label{eq:Kbar-solution}
\end{equation}
Eq. \eqref{eq:K-solution} can be shown by using the identity
\begin{equation}\label{identity1}
\sum_{p=1}^k \frac{\prod_{a=1}^{k-1} (y_p -x_a)}{\prod_{j\neq p}(y_p-y_j)} =1,
\end{equation}
while Eq. \eqref{eq:Kbar-solution} can be shown by using the identity
\begin{equation}\label{identity2}
\sum_{p=1}^k \frac{\left(\prod_{j \neq p} y_j \right)\prod_{a=1}^{k-1} (y_p -x_a)}{\prod_{j\neq p}(y_p-y_j)} = \prod_{a=1}^{k-1} x_a.
\end{equation}
Both \eqref{identity1} and \eqref{identity2} are consequences of the Lagrange interpolation formula for the function $w(z) = \prod_{a=1}^{k-1}(z-x_a)$:
\[
w(z) = \sum_{p=1}^k w(y_p) \prod_{j \neq p}\frac{z-y_j}{y_p-y_j}.
\]
To write Eqs. \eqref{eq:K-solution} and \eqref{eq:Kbar-solution} in determinant forms, define
\begin{equation}
\Delta(\bm{x},\bm{y})
=
\prod_{a>b}(x_{b}-x_{a})(y_{a}-y_{b}).
\label{eq:vandermonde-definition}
\end{equation}
Then
\begin{equation}
K_{k}(\bm{x}\mid\bm{y})
=
\frac{\prod_{a=1}^{k}y_{a}^{k}}
{\Delta(\bm{x},\bm{y})}
\det_{i,j}\left(\frac{1}{y_{i}-x_{j}}\right)
\label{eq:K-cauchy}
\end{equation}
and
\begin{equation}
\overline{K}_{k}(\bm{x}\mid\bm{y})
=
\frac{(-1)^{k}\prod_{a=1}^{k}x_{a}^{k-1}y_{a}}
{\Delta(\bm{x},\bm{y})}
\det_{i,j}\left(\frac{1}{y_{i}-x_{j}}\right).
\label{eq:Kbar-cauchy}
\end{equation}
These expressions follow from the Cauchy determinant identity:
\[
\det_{i,j}\left(\frac{1}{y_{i}-x_{j}}\right) = \frac{\Delta(\bm{x},\bm{y})}{\prod_{i,j=1}^k(y_i-x_j)}.
\]

\subsubsection{Determinant form of the scalar product}

Define
\begin{align}
U(y,x)
&=y^{k-1}a(x)d(y)\,\frac{1}{y-x},
\label{eq:U-definition}\\
V(y,x)
&=x^{k-1}a(y)d(x)\,\frac{1}{x-y}.
\label{eq:V-definition}
\end{align}
Let $P_\alpha$ and $P_\gamma$ be the parities of the permutations
\[
\begin{aligned}
P(\alpha_1, \cdots, \alpha_m, \overline{\alpha}_1,\cdots,\overline{\alpha}_{k-m}) &= (1,2,\cdots,k),\\
P(\gamma_1, \cdots, \gamma_m, \overline{\gamma}_1,\cdots,\overline{\gamma}_{k-m}) &= (1,2,\cdots,k).
\end{aligned}
\]
We have the determinant formula
\begin{equation}\label{detexpand}
\det_{i,j} \left[ U(y_i,x_j) + V(y_i,x_j) \right] = \sum_{\alpha \cup \overline{\alpha}, \gamma\cup \overline{\gamma}}(-1)^{P_\alpha+P_\gamma} \det_{i \in \alpha, j \in \gamma} U(y_i,x_j)\,\det_{i\in \overline{\alpha},j\in \overline{\gamma}} V(y_i,x_j)
\end{equation}
Substituting \eqref{eq:K-cauchy}, \eqref{eq:Kbar-cauchy} and \eqref{eq:kernel-factorization} into
\eqref{eq:general-scalar-product} and expanding the resulting determinant according to \eqref{detexpand}, we get
\begin{equation}
S_{k}(\bm{x}\mid\bm{y})
=
\frac{\prod_{a=1}^{k}y_{a}}
{\Delta(\bm x,\bm y)}
\;\det_{i,j}J_{ij},
\label{eq:scalar-product-determinant}
\end{equation}
where
\begin{equation}
J_{ij}=U(y_{i},x_{j})+V(y_{i},x_{j}).
\label{eq:J-definition}
\end{equation}

\subsubsection{On-shell square norm}

At the five-vertex point $t=0$, the vacuum eigenvalues specialize to
\begin{equation}
a(x)=x^{-\ell}P(x),
\qquad
d(x)=1,
\qquad
P(x)=\prod_{i=1}^{N}\left(1-\frac{x}{\mu_{i}}\right).
\label{eq:five-vertex-a-d}
\end{equation}

For a Bethe root set $\bm{x}$, write
\[
X_{\Pi}=\prod_{a=1}^{k}x_{a}.
\]
From the five-vertex Bethe equations \eqref{BAEs}, on any Bethe root set $\bm{x}$,
\begin{equation}
a(x_a)= x_a^{-\ell} P(x_a) =(-1)^{k-1}Q \,x_a^k/X.
\label{eq:on-shell-a-relation}
\end{equation}

Using \eqref{eq:five-vertex-a-d}, the entries \eqref{eq:J-definition} are
\begin{equation}
J_{ij}
=
\frac{x_{j}^{-\ell} y_i^{k-1}P(x_{j})}
{y_{i}-x_{j}}
+
\frac{x_{j}^{k-1}y_{i}^{-\ell}P(y_{i})}
{x_{j}-y_{i}}.
\label{eq:J-specialized}
\end{equation}


We now let $y_{a}\to x_{a}$ for all $a=1,\cdots,k$, with $\bm x$ satisfying the Bethe ansatz equations.
For $i\neq j$, substitution of \eqref{eq:on-shell-a-relation} into
\eqref{eq:J-specialized} gives, before taking the coinciding-point limit,
\[
J_{ij}
=
\frac{(-1)^{k-1}Q}{X_{\Pi}}\,
\frac{x_{j}^{k}y_{i}^{k-1}}{y_{i}-x_{j}}
+
\frac{(-1)^{k-1}Q}{Y_{\Pi}}\,
\frac{y_{i}^{k}x_{j}^{k-1}}{x_{j}-y_{i}} +O(|\bm x-\bm y|),
\qquad
Y_{\Pi}=\prod_{a=1}^{k}y_{a}.
\]
Consequently, 
\begin{equation}
\lim_{ \bm y \to \bm x}J_{ij} =
\frac{(-1)^{k}Q}{X_{\Pi}}\,x_{i}^{k-1}x_{j}^{k-1},
\qquad i\neq j.
\label{eq:J-off-diagonal-limit}
\end{equation}


For $i=j$, write \eqref{eq:J-specialized} as
\[
J_{ii}(y_{i},x_{i})=\frac{1}{y_{i}-x_i} \left[ x_i^{-\ell} y_i^{k-1} P(x_i) - x_i^{k-1} y_i^{-\ell} P(y_i) \right],
\]
we find
\begin{equation}
\lim_{\bm y \to \bm x}J_{ii}
=
P(x_{i})x_{i}^{k-\ell-2}
\left[
k-1+\ell
+\sum_{b=1}^{N}\frac{x_{i}}{\mu_{b}-x_{i}}
\right].
\label{eq:J-diagonal-limit}
\end{equation}
The Bethe equation \eqref{eq:on-shell-a-relation} converts this to
\begin{equation}
\lim_{\bm y \to \bm x} J_{ii}
=
\frac{(-1)^{k-1}Q}{X_{\Pi}}\,x_{i}^{2k-2}
\left[
k-1+\ell
+\sum_{b=1}^{N}\frac{x_{i}}{\mu_{b}-x_{i}}
\right].
\label{eq:J-diagonal-on-shell}
\end{equation}
Equations \eqref{eq:J-off-diagonal-limit} and
\eqref{eq:J-diagonal-on-shell} can be combined as
\begin{equation}
\lim_{\bm y \to \bm x} J_{ij} =
\frac{(-1)^{k-1}Q}{X_{\Pi}}\,x_{i}^{k-1}x_{j}^{k-1}\Omega_{ij},
\label{eq:J-unified-limit}
\end{equation}
where
\begin{equation}
\Omega_{ij}
=
\delta_{ij}
\left(
k+\ell
+\sum_{b=1}^{N}\frac{x_{i}}{\mu_{b}-x_{i}}
\right)-1.
\label{eq:Omega-definition}
\end{equation}
Equivalently, eliminating $Q$ from Eq. \eqref{eq:J-unified-limit} with \eqref{eq:on-shell-a-relation} gives
\begin{equation}
\lim_{\bm y \to \bm x} J_{ij} =
P(x_{i})x_{i}^{-\ell-1}x_{j}^{k-1}\Omega_{ij}.
\label{eq:J-P-factorization}
\end{equation}
Therefore
\begin{equation}
\lim_{\bm y \to \bm x} \det J = 
\left(
\prod_{i=1}^{k}
P(x_{i})x_{i}^{k-\ell-2}
\right)\det\Omega .
\label{eq:detJ-limit}
\end{equation}
Combining \eqref{eq:scalar-product-determinant} and
\eqref{eq:detJ-limit}, we obtain the on-shell square norm
\begin{equation}
n(\bm{x})
=
\frac{
\displaystyle\prod_{i=1}^{k}
x_{i}^{k-\ell-1}P(x_{i})
}{
\Delta(\bm x,\bm x)
}
\;\det_{i,j}\Omega_{ij},
\label{eq:on-shell-square-norm}
\end{equation}
where $\Omega_{ij}$ is given by \eqref{eq:Omega-definition}.  

\section{$3d$ $\mathcal N=2$ Chern--Simons--matter theory and the level structure}
\label{sec:CSM}

In this section we compare the integrable system with the A-twisted $3d$ $\mathcal N=2$
Chern--Simons--matter theory on $S^{1}\times\Sigma _{g}$ and demonstrate the Bethe/gauge correspondence via the equivalence between the TQFT structures of the two theories. This in particular implies that the Frobenius algebra on the Hilbert space $\mathcal{H}^{(s)}_k$ defined in Sec. \ref{sec:FA} is isomorphic to the algebra of Wilson loops with an appropriate choice of the CS levels, which has been identified with the equivariant quantum K-theory of Grassmannians with level structure \cite{Jockers2018, Jockers:2019lwe, Huq-Kuruvilla:2025nlf}. The correspondence in the $\ell = 0$ case was discussed in \cite{Ueda:2019qhg}. 

The gauge group of the Chern--Simons-matter theory is $U(k)$, and there are $N$ chiral multiplets in the fundamental representation with a $U(N)$ global symmetry. There are integer- or half-integer-valued CS levels in this theory. The gauge CS level splits into a $U(1)$ part $\kappa_{U(1)}$ and an $SU(k)$ part $\kappa_{SU(k)}$. There are also gauge-flavor mixed CS levels $\kappa^{(3)}_i, i=1,\cdots,N$. 
According to the dictionary proposed in \cite{Jockers:2019lwe, Huq-Kuruvilla:2025nlf}, in order to reproduce the Ruan-Zhang levels with twisting given by $\det^{-\ell} \mathcal S$, we take the gauge and gauge--flavor CS levels to be
\begin{equation}
\kappa ^{(1)}=\kappa _{SU(k)}=\ell-\frac N2+k,
\qquad
\kappa ^{(2)}
 =\frac1k\bigl(\kappa _{U(1)}-\kappa _{SU(k)}\bigr)=-1,
\qquad
\kappa ^{(3)}_{i}=\frac12 .
\label{eq:level-CS-levels}
\end{equation}
We assume $\ell$ is in the geometric window, i.e. $-N/2 < \kappa^{(1)} \leq N/2+1$.

The three levels in \eqref{eq:level-CS-levels} determine the saddle-point
equations and hence the Wilson loop OPE algebra.  To reproduce also the
Frobenius pairing, we choose
\begin{equation}
r=0,\qquad n_{i}=0,\qquad
\kappa ^{(4)}=\frac N2-\ell,\qquad
\kappa ^{(5)}_{i}=-\frac k2,\qquad
\kappa ^{(6)}_{ij}=0 .
\label{eq:level-Frobenius-parameters}
\end{equation}
Here $r$ is the R-charge of the chiral multiplets, $n_i$ are their background
flavor fluxes, and $\kappa^{(4)},\kappa^{(5)}_i,\kappa^{(6)}_{ij}$ are the
remaining gauge--R, flavor--R, and flavor--flavor levels.  As in the zero level
case, changing these latter parameters changes the pairing but not the
Wilson loop structure constants.

\subsection{Algebra of Wilson loops and quantum $K$-ring of Grassmannians with level structure}
\label{sec:Wilson-algebra-level}

Let $u_a$, $a=1,\ldots,k$, denote the eigenvalues of the BPS Wilson loop wrapping $S^{1}$, and let $z_i$, $i=1,\ldots,N$, be the eigenvalues of the background
flavor Wilson loops.  The BPS Wilson loop for the background
topological $U(1)$ field is denoted by $Q$, which will be identified with the
Novikov variable of the integrable system.  
For the levels \eqref{eq:level-CS-levels}, the effective twisted superpotential on the Coulomb branch is
\begin{equation}
\begin{aligned}
\mathcal W_{\ell}(\bm u,z)
={}&\frac{k+\ell}{2}\sum_{a=1}^{k}(\ln u_a)^2
-\frac12\left(\sum_{a=1}^{k}\ln u_a\right)^2
+\sum_{i=1}^{N}\sum_{a=1}^{k}\ln z_i\,\ln u_a\\
&+\bigl(\ln Q+\pi i(k-1)\bigr)\sum_{a=1}^{k}\ln u_a
+\sum_{i=1}^{N}\sum_{a=1}^{k}\operatorname{Li}_{2}(u_a z_i^{-1}) \,+ \frac{N}{4}\sum_{i=1}^N (\ln z_i)^2 ,
\end{aligned}
\label{eq:level-twisted-superpotential}
\end{equation}
where $\operatorname{Li}_{2}(x)$ is the dilogarithm function which satisfies $
\frac{\mathrm{d}}{\mathrm{d} \ln x} \operatorname{Li}_{2}(x) = -\ln (1-x)$. $z_i$ is related to the twisted masses $m_i$ of the matter fields by $z_i = \exp(2\pi i m_i)$, $i=1,\cdots,N$.
The Hessian of the superpotential in the logarithmic variables is
\begin{equation}
H^{(\ell)}_{ab}(\bm u,z)
:=\frac{\partial^2\mathcal W_{\ell}(\bm u,z)}
{\partial\ln u_a\,\partial\ln u_b}
=\delta_{ab}\left(k+\ell+
\sum_{i=1}^{N}\frac{u_a}{z_i-u_a}\right)-1 .
\label{eq:level-Hessian}
\end{equation}
The saddle-point equations
$\exp(\partial_{\ln u_a}\mathcal W_{\ell})=1$ read\footnote{The factor $\prod_{i=1}^N z_i$ is absorbed in $Q$ through a redefinition.}
\begin{equation}\prod_{i=1}^{N}\left(1-\frac{u_a}{z_i}\right)=(-1)^{k-1}Q\, u_a^{\ell}\, \prod_{b=1}^k \frac{u_a}{u_b},
\qquad a=1,\ldots,k .
\label{eq:level-gauge-saddle-polynomial}
\end{equation}
We denote by $\mathrm {Sol}_{\ell}(k,N)$ the set of Weyl orbits of regular solutions of \eqref{eq:level-gauge-saddle-polynomial},
that is, solutions modulo permutations of $u_1,\ldots,u_k$ with $u_a \neq u_b$ if $a \neq b$.

An arbitrary symmetric Laurent polynomial in $u_a$, with Laurent-polynomial
coefficients in $z_i$, is the saddle-point value of a polynomial in
supersymmetric gauge and flavor Wilson loops.  
To define the analog of  the Schubert basis on the gauge-theory side, put
\[
Z_i:=1-z_i^{-1},\qquad
Z:=(Z_1,\ldots,Z_N),
\]
and let $\mathcal W_{\lambda}$, $\lambda\in\mathcal A_{k,N-k}$, be the operator in the algebra of Wilson loops whose saddle-point value is
\begin{equation}
\mathcal W_{\lambda}\big|_{\rm saddle}
=f_{\lambda}(\bm u\mid Z)
=G_{\lambda}(1-u_1,\ldots,1-u_k\mid Z) .
\label{eq:Schubert-Wilson-loop}
\end{equation}
In particular, $\mathcal W_{\emptyset}=1$.  Since the factorial Grothendieck
polynomials generate the space of symmetric polynomials in the Bethe roots \cite{Gorbounov:2014bra}, the operators in the Wilson loop algebra can be expressed as polynomials in the operators $\mathcal W_\lambda$.

We next recall the localization formula, specialized to the CS-matter theory under consideration.  Let
$\widehat{\mathcal O}_{s}$ be Wilson loop observables with saddle-point values
$\mathcal O_s(u,z)$.  Their genus-$g$, $n$-point correlation function is \cite{Closset:2016arn}
\begin{equation}
\left\langle\prod_{s=1}^{n}\widehat{\mathcal O}_{s}
\right\rangle_{S^{1}\times\Sigma_g}
=\frac1{k!}\oint\prod_{a=1}^{k}\frac{du_a}{2\pi i\,u_a}
\sum_{m_1,\ldots,m_k\geq0}
\left(\prod_{s=1}^{n}\mathcal O_s(u,z)\right)\, Z^{(g)}_{\rm CS}\,
Z^{(g)}_{\rm vec}\,Z^{(g)}_{\rm chi}\,
\left(\det H^{(\ell)}\right)^g .
\label{eq:level-localization-flux}
\end{equation}
Writing $m=\sum_a m_a$, the factors for the choices
\eqref{eq:level-CS-levels}--\eqref{eq:level-Frobenius-parameters} are
\[
\begin{aligned}
Z^{(g)}_{\rm CS}
={}&Q^m
\prod_{a=1}^{k}u_a^{(k+\ell-N/2)m_a-m+(g-1)(N/2-\ell)}
\prod_{i=1}^{N}z_i^{m/2-(g-1)k/2},\\
Z^{(g)}_{\rm vec}
={}&(-1)^{(k-1)m}
\prod_{1\leq a\neq b\leq k}(1-u_a u_b^{-1})^{1-g},\\
Z^{(g)}_{\rm chi}
={}&\prod_{i=1}^{N}\prod_{a=1}^{k}
\left(\frac{(u_a z_i^{-1})^{1/2}}{1-u_a z_i^{-1}}
\right)^{m_a+1-g} .
\end{aligned}
\]
For $g=0,1$, the contours are the Jeffrey--Kirwan contours enclosing the
matter poles $u_a=z_i$, as in [2].  At higher genus we use the same prescription
as there: the magnetic-flux sums are performed first, with the standard
regularization of the non-projective vector-multiplet poles when required.

After summing over the magnetic fluxes, equation
\eqref{eq:level-localization-flux} becomes a sum over the solutions of
\eqref{eq:level-gauge-saddle-polynomial}:
\begin{equation}
\left\langle\prod_{s=1}^{n}\widehat{\mathcal O}_{s}
\right\rangle_{S^{1}\times\Sigma_g}
=\sum_{u\in\mathrm{Sol}_{\ell}(k,N)}
\left(\prod_{s=1}^{n}\mathcal O_s(u,z)\right)
\mathcal H_{\ell}(u,z)^{1-g},
\label{eq:level-localization-saddle}
\end{equation}
where, with the parameters given by \eqref{eq:level-Frobenius-parameters},
\begin{equation}
\mathcal H_{\ell}(u,z)=
\frac{\displaystyle
\prod_{a>b}(u_a-u_b)^2
\prod_{a=1}^{k}u_a^{\ell+1-k}
\prod_{i=1}^{N}z_i^k}
{\displaystyle
\prod_{a=1}^{k}\prod_{i=1}^{N}(z_i-u_a)}\,
\left(\det H^{(\ell)}(u,z)\right)^{-1} .
\label{eq:level-localization-weight}
\end{equation}
Thus the entire genus dependence is contained in the power $1-g$ of a single
on-shell weight.  This observation is the localization counterpart of the handle
insertion in the two-dimensional TQFT.

The OPE defines the product of the Wilson loop algebra by
\begin{equation}
{\mathcal W}_{\lambda}\,{\mathcal W}_{\mu}
=\sum_{\rho} N_{\lambda\mu}{}^{\rho}\,
{\mathcal W}_{\rho},
\label{eq:Wilson-OPE}
\end{equation}
where the coefficients are determined by inserting the left-hand side into an
arbitrary correlation function.  Since genus-zero three-point functions and the
nondegenerate two-point form determine these coefficients, to see the TQFT structures of the integrable system and the CS-matter theory are equivalent, it remains to compare
the on-shell weight \eqref{eq:level-localization-weight} with the Bethe norm.

\subsection{The Bethe/gauge correspondence}
\label{sec:Bethe-gauge-level}

We identify the gauge-theory and integrable-system variables by
\[
u_a=x_a,\qquad z_i=\mu_i.
\]
Then $U_{\Pi}=X_{\Pi}$ and $Z=\Lambda$. The gauge saddle
equation \eqref{eq:level-gauge-saddle-polynomial} becomes
\begin{equation}
(-1)^{k-1}X_{\Pi}P(x_a)=Q x_a^{k+\ell},
\qquad a=1,\ldots,k .
\label{eq:gauge-saddle-is-BAE}
\end{equation}
This is exactly the five-vertex Bethe equation \eqref{BAEs} with level
$\ell$. Consequently, in the geometric and semisimple regime,
$\mathrm{Sol}_{\ell}(k,N)$ is precisely the set $\{\bm x_{\nu} ~|~\nu\in\mathcal
A_{k,N-k}\}$ of Bethe roots. 

The Hessian also agrees with the matrix \eqref{eq:Omega-definition} in the determinant formula \eqref{eq:on-shell-square-norm} for the norm:
\begin{equation}
H^{(\ell)}_{ab}(x,\mu)
=\delta_{ab}\left(k+\ell+
\sum_{i=1}^{N}\frac{x_a}{\mu_i-x_a}\right)-1
=\Omega_{ab}(\bm x).
\label{eq:Hessian-is-Omega}
\end{equation}
To display
the comparison with the norm explicitly, define
\[
\varepsilon_k:=(-1)^{k(k-1)/2},
\qquad
\mathfrak n(\bm x):=\varepsilon_k n(\bm x) .
\]
The square norm of Section~3.3 then gives
\begin{equation}
\mathfrak n(\bm x)=
\frac{\displaystyle
\prod_{a=1}^{k}x_a^{k-\ell-1}P(x_a)}
{\displaystyle\prod_{a>b}(x_a-x_b)^2}\,
\det\Omega(\bm x) .
\label{eq:unsigned-level-norm}
\end{equation}
Using
$\prod_a P(x_a)=\prod_{a,i}(\mu_i-x_a)/\prod_i\mu_i^k$, we obtain the identity $
\mathcal H_{\ell}(x,\mu)=\mathfrak n(\bm x)^{-1}$, or equivalently
$\mathcal H_{\ell}(x,\mu)=\varepsilon_k\,n(\bm x)^{-1}$.
Thus the level deformation changes both the saddle equations and the
localization measure in exactly the way required by the on-shell Bethe norm.
Substituting \eqref{eq:Schubert-Wilson-loop} into
\eqref{eq:level-localization-saddle} then yields
\begin{equation}
\left\langle\prod_{s=1}^{n}\mathcal W_{\lambda_s}
\right\rangle_{S^{1}\times\Sigma_g}
=\sum_{\nu\in\mathcal A_{k,N-k}}
\left(\prod_{s=1}^{n}f_{\lambda_s}(\bm x_{\nu}\mid\Lambda)\right)
\mathfrak n(\bm x_{\nu})^{g-1}.
\label{eq:Wilson-genus-g-saddle}
\end{equation}
Therefore, according to Eq. \eqref{genusg},
\begin{equation}
\left\langle\prod_{s=1}^{n}\mathcal W_{\lambda_s}
\right\rangle
= \varepsilon_k^{g-1} \sum_{\nu\in\mathcal A_{k,N-k}}
\left(\prod_{s=1}^{n}f_{\lambda_s}(\bm x_{\nu}\mid\Lambda)\right)
n(\bm x_{\nu})^{g-1}
=\varepsilon_k^{g-1} C^{(g)}_{\lambda_1\cdots\lambda_n} .
\label{eq:Wilson-is-TQFT-correlator}
\end{equation}
The constant $\varepsilon_k$ is independent of $Q$ and $\mu_i$ and merely
reflects the overall sign convention of the bilinear Bethe norm in Sec. \ref{sec:determinant-square-norm}.
If that sign is absorbed into the definition of the square norm, then \eqref{eq:Wilson-genus-g-saddle} and
\eqref{genusg} coincide without the sign.

In particular, the genus-zero two- and three-point functions give
\begin{equation}
\eta_{\lambda\mu}
=\varepsilon_k\left\langle\mathcal W_{\lambda}\mathcal W_{\mu}
\right\rangle_{S^{1}\times S^2},
\qquad
C^{(0)}_{\lambda\mu\nu}
=\varepsilon_k\left\langle\mathcal W_{\lambda}\mathcal W_{\mu}\mathcal W_{\nu}
\right\rangle_{S^{1}\times S^2}.
\label{eq:Wilson-pairing-three-point}
\end{equation}
Raising an index with $\eta^{-1}$ therefore identifies the OPE coefficients in
\eqref{eq:Wilson-OPE} with the structure constants \eqref{structureconstant}:
\begin{equation}
\mathcal W_{\lambda}\mathcal W_{\mu}
=\sum_{\nu\in\mathcal A_{k,N-k}}C_{\lambda\mu}{}^{\nu}\,
\mathcal W_{\nu}.
\label{eq:Wilson-is-QK-product}
\end{equation}
The sign $\varepsilon_k$ cancels in this operation.
Hence the map
\begin{equation}
|\lambda\rangle\longmapsto\mathcal W_{\lambda}
\label{eq:QK-Wilson-isomorphism}
\end{equation}
is an isomorphism between the Frobenius algebra $\mathcal H^{(s)}_k$ defined in Sec. \ref{sec:FA} and the
Wilson loop algebra, and identifies both with
$QK^{\ell}_T(\operatorname{Gr}(k,N))$, including its Ruan--Zhang level structure.

The IR duality between the $U(k)$ Chern--Simons-matter theory with $N$ fundamental matter fields and the $U(N-k)$ Chern--Simons-matter theory with $N$ antifundamental matter fields \cite{Closset:2023vos}  corresponds to the Grassmann duality between the quantum K-theories of $\Gr(k,N)$ and $\Gr(N-k,N)$ with level structures as we discussed in Sec. \ref{sec:duality}. This is also consistent with the duality of the subsectors of the integrable models of Sec. \ref{sec:duality} via the Bethe/gauge correspondence. Again, the duality holds only when the levels of both theories are in the geometric window, i.e. $|\kappa^{(1)}| < N/2$.

\section{Conclusion}\label{sec:conclusion}

This paper introduces a quantum integrable system whose Bethe algebra in a subsector realizes the equivariant quantum K-theory of Grassmannians with Ruan–Zhang level structure. Starting with an R-matrix obtained by a Drinfeld twist of $U_q(\mathfrak sl_2)$, the model combines a primary spin chain of length $N$ with a secondary chain of length $|\ell|$: a $q$-boson chain for $\ell>0$ and a second spin chain with a different Lax operator for $\ell<0$. In the $k$-excitation sector, both models yield the same Bethe equations in the five-vertex limit $q\to0$, reproducing the relations of the level-$\ell$ quantum K-ring.
Within the geometric window $-k<\ell\le N-k+1$, we constructed the associated Frobenius algebra and TQFT structure. Factorial Grothendieck polynomials provide the wave functions in the Schubert basis, while correlation functions at arbitrary genus are expressed as sums over Bethe roots weighted by powers of their square norms. An Izergin–Korepin argument gives a determinant formula for these norms, with the level entering explicitly.
There is also a Bethe/gauge correspondence with the A-twisted 3d $\mathcal N=2 ~U(k)$ Chern–Simons–matter theory with $N$ fundamental chiral multiplets. The gauge-theory saddle equations coincide with the Bethe equations, the twisted-superpotential Hessian matches the matrix in the norm determinant, and the localization measure agrees with the inverse Bethe norm. Consequently, the Wilson loop OPE algebra is identified with the integrable system’s Frobenius algebra and with $QK_T^\ell(\mathrm{Gr}(k,N))$. The construction also explains Grassmann duality: it exchanges positive- and negative-level models, corresponding to spin–boson and spin–spin sectors with $k$ and $N-k$ excitations.

There are further problems one can consider. In \cite{Mihalcea25}, the action of the Yang-Baxter algebra defined in \cite{Gorbounov:2014bra} was described as geometrically defined operators acting on the equivariant quantum K-rings of the Grassmannians. One can try to generalize this correspondence between integrable systems and geometry to the cases with nonzero levels. Moreover, turning on nonvanishing $q$ in the integrable system constructed in Sec. \ref{sec:ABA} corresponds to adding a matter field in the adjoint representation of $U(k)$ to the 3d CS-matter theory. In the $q \rightarrow 0$ limit, this field decouples and we recover the theory for the quantum K-theory of Grassmannians. One can ask what the algebraic and geometric interpretation of this $q$-deformation is for the quantum K-theory with level structure. There should also be generalizations of the construction of this paper that incorporate the quantum K-theory of general flag varieties with level structure. 

\subsection*{Acknowledgements}

This work is supported by the National Natural Science Foundation of China (Grant No.~12475005), the Natural Science Foundation of Shanghai Municipality (Grant No.~24ZR1468600), and the Fundamental Research Funds for the Central Universities.

\bibliographystyle{utphys.bst}
\bibliography{ref}

\end{document}